\documentclass[10pt,twocolumn]{article}

\usepackage[T1]{fontenc}
\usepackage{newtxtext,newtxmath}
\usepackage[final]{microtype}

\usepackage[
    paperwidth=210mm,
    paperheight=279mm,
    left=14mm,
    right=11.4mm,
    top=17mm,
    bottom=16mm,
    headheight=12bp,
    headsep=6bp,
    footskip=9mm
]{geometry}

\usepackage{graphicx}
\usepackage{array}
\usepackage{tabularx}
\usepackage{booktabs}
\usepackage{multirow}
\usepackage{amsmath}
\usepackage{xcolor}
\usepackage{titlesec}
\usepackage{caption}
\usepackage{multicol}
\usepackage{placeins}
\usepackage{fancyhdr}
\usepackage{url}
\usepackage{marvosym}

\usepackage[switch,mathlines]{lineno}
\usepackage{etoolbox}

\newsavebox{\FirstAffiliationBox}
\newlength{\FirstAffiliationHeight}
\newlength{\OriginalTextHeight}

\makeatletter

\newcommand{\reservefirstaffiliations}{%
    \global\OriginalTextHeight=\textheight
    \global\FirstAffiliationHeight=
        \dimexpr\ht\FirstAffiliationBox+
        \dp\FirstAffiliationBox+12bp\relax
    \global\advance\textheight by -\FirstAffiliationHeight
    \global\advance\@colht by -\FirstAffiliationHeight
    \global\@colroom=\@colht
    \global\vsize=\@colroom
}

\pretocmd{\@outputpage}{%
    \ifnum\value{page}=1\relax
        \ifdim\FirstAffiliationHeight>0pt\relax
            \setbox\@outputbox=\vbox{%
                \unvbox\@outputbox
                \vskip 6bp
                \hrule height 0.4pt
                \vskip 5.6bp
                \nointerlineskip
                \hbox to \textwidth{%
                    \usebox{\FirstAffiliationBox}\hss
                }%
            }%
            \global\textheight=\OriginalTextHeight
        \fi
    \fi
}{}{\PackageError{firstaffiliations}
    {Output routine patch failed}{}}

\makeatother

\modulolinenumbers[1]

\usepackage[super,sort&compress]{natbib}
\setcitestyle{super,comma}
\definecolor{nbeBlue}{HTML}{0068A5}

\usepackage[
    colorlinks=true,
    linkcolor=nbeBlue,
    citecolor=nbeBlue,
    urlcolor=nbeBlue
]{hyperref}

\makeatletter
\renewcommand\normalsize{%
    \@setfontsize\normalsize{9.25bp}{12bp}%
    \abovedisplayskip=6bp
    \belowdisplayskip=6bp
    \abovedisplayshortskip=3bp
    \belowdisplayshortskip=3bp
    \let\@listi\@listI
}
\makeatother

\AtBeginDocument{\normalsize}

\titleformat{\section}
    {\normalfont\bfseries
    \fontsize{11.5bp}{14bp}\selectfont}
    {}{0pt}{}

\titleformat{\subsection}
    {\normalfont\bfseries
    \fontsize{9.5bp}{12bp}\selectfont}
    {}{0pt}{}

\titleformat{\subsubsection}[runin]
    {\normalfont\bfseries
    \fontsize{9.25bp}{12bp}\selectfont}
    {}{0pt}{}[.]

\titlespacing*{\section}
    {0pt}{9bp}{3bp}

\titlespacing*{\subsection}
    {0pt}{6bp}{1bp}

\titlespacing*{\subsubsection}
    {0pt}{5bp}{0.5em}

\DeclareCaptionFont{nbe}{
    \fontsize{8.5bp}{10.75bp}\selectfont
}

\DeclareCaptionLabelSeparator{nbe}{
    \space|\space
}

\DeclareCaptionFormat{nbewide}{%
    \parbox{\dimexpr\linewidth-2pt\relax}{%
        \setlength{\multicolsep}{0pt}
        \setlength{\columnsep}{3.4mm}
        \begin{multicols}{2}
        #1#2#3
        \end{multicols}
        \par\kern6bp\hrule height 0.25pt\kern2bp
    }
}

\renewcommand{\figurename}{Fig.}


\newcommand{\figref}[2]{\hyperref[#1]{\ref*{#1}#2}}

\fancypagestyle{nbeFirst}{
    \fancyhead{}
    
}

\begin{document}

\begin{lrbox}{\FirstAffiliationBox}
\begin{minipage}{\textwidth}

\sffamily
\fontsize{7.5bp}{9.5bp}\selectfont
\setlength{\parindent}{0pt}
\noindent

\textsuperscript{1}School of Information Science and
Engineering, East China University of Science and
Technology, Shanghai 200237, China.
\textsuperscript{2}Department of Bioengineering,
University of California San Diego,
La Jolla, CA 92093-0412, USA.
\textsuperscript{3}Swartz Center for Computational
Neuroscience, Institute for Neural Computation,
University of California San Diego,
La Jolla, CA 92093, USA.
\textsuperscript{4}Lingang Laboratory,
Shanghai, China.
\textsuperscript{5}School of Mathematics,
East China University of Science and Technology,
Shanghai 200237, China.
\textsuperscript{6}Systems Research Institute,
Polish Academy of Sciences, Poland.
\textsuperscript{7}RIKEN Advanced Intelligence
Project, Japan.
\textsuperscript{8}Tokyo University of Agriculture
and Technology, Fuchu, Japan.
\textsuperscript{9}Key Laboratory of Smart
Manufacturing in Energy Chemical Process,
Ministry of Education, East China University
of Science and Technology, Shanghai 200237, China.
\textsuperscript{10}ECUST Medical-Engineering
Integration Innovation Center,
Shanghai 200237, China.
\textsuperscript{11}State Key Laboratory of Neuroscience,
Institute of Neuroscience,
CAS Center for Excellence in Brain Science and
Intelligence Technology,
Chinese Academy of Sciences,
Shanghai 200031, China.
\textsuperscript{12}Shanghai Center for Brain Science
and Brain-Inspired Technology,
Shanghai 201602, China.
\Letter\ e-mail:
\href{mailto:jinjingat@gmail.com}{jinjingat@gmail.com}.

\par
\end{minipage}
\end{lrbox}

\twocolumn[{
\begin{@twocolumnfalse}


\noindent
{\sffamily\bfseries
\fontsize{16bp}{19bp}\selectfont
Research article preprint\par}

\vspace{17bp}


\noindent
{\sffamily\bfseries
\fontsize{10bp}{12bp}\selectfont
Article\par}

\hrule

\vspace{4bp}


{\raggedright\bfseries
\fontsize{25bp}{27bp}\selectfont

Diffusion-based restoration and learning of motor cortical representations for continuous movement decoding

\par}

\vspace{22bp}

\hrule

\vspace{5bp}


\noindent
\begin{minipage}[t]{0.32\textwidth}

\vspace{0pt}

\sffamily
\fontsize{8.5bp}{11bp}\selectfont

preprint

\vspace{5bp}

\hrule

\vspace{5bp}

Research article

\end{minipage}\hfill%
\begin{minipage}[t]{0.66\textwidth}

\vspace{0pt}

{\sffamily\bfseries
\fontsize{10.5bp}{13.5bp}\selectfont
\raggedright
\noindent
\mbox{Jia Li\textsuperscript{1}},
\mbox{Bin Min\textsuperscript{4}},
\mbox{Zhouyu Ji\textsuperscript{1}},
\mbox{Kai Liu\textsuperscript{4}},
\mbox{Ke Qin\textsuperscript{5}},
\mbox{Junxian Li\textsuperscript{5}},
\mbox{Shurui Li\textsuperscript{5}},
\mbox{Zhengze Wang\textsuperscript{4}},
\mbox{Tianmeng He\textsuperscript{4}},
\mbox{Andrzej Cichocki\textsuperscript{6,7,8}},
\mbox{Chengyu Li\textsuperscript{4,11,12}},
\mbox{Tzyy-Ping Jung\textsuperscript{2,3}}
\&~\mbox{Jing Jin\textsuperscript{1,5,9,10}\,\Letter}
\par}

\vspace{9bp}

\hrule

\vspace{6bp}


{\normalfont\fontsize{10bp}{13.5bp}\selectfont
\setlength{\parindent}{0pt}

For chronic intracortical neural recordings, accurate continuous movement trajectory decoding requires careful consideration of neural signal heterogeneity and the dynamical relationships between high-dimensional neural population activity and motor behaviour. Here we propose a two-stage trajectory-conditioned diffusion distillation framework for decoding movement trajectories from intracortical neural signals. Using 512-channel MERF ultraflexible microelectrode arrays, we collected neural spike data from the motor cortex of non-human primate rhesus macaque over a period of approximately one year. Through an eight-direction center-out reaching task, we found that partially degraded neural activity retains behaviour-related information available for motor decoding, and that trajectory-conditioned diffusion preserves population activity statistics, direction tuning of recorded neural units and direction-dependent population response patterns. Our offline evaluation demonstrated high trajectory-decoding correlations for the diffusion distillation framework, outperforming the other evaluated decoding models and diffusion methods. Trajectory-conditioned diffusion distillation exhibited particularly favourable decoding performance in challenging trajectory regions, such as movement endpoints. Experiments using a controlled neural simulation system showed that the diffusion distillation framework could recover behaviour-related neural structures and preserve more movement-related information. Our study highlights the potential of diffusion distillation to exploit high-dimensional neural–behavioural dynamics retained in degraded neural activity for improving motor decoding in intracortical brain–computer interfaces.

\par}

\end{minipage}

\par
\vspace{14bp}

\end{@twocolumnfalse}
}]

\thispagestyle{nbeFirst}
\reservefirstaffiliations
\noindent


Intracortical brain--computer interfaces (iBCIs) translate
motor-related neural population activity into continuous
control signals for applications such as cursor control,
robotic arm control and restoration of limb movement
\cite{ref1,ref2,ref3,ref4,ref5,ref6}.
Movement direction, velocity and trajectory are encoded
in the temporally structured activity of cortical neural
populations\cite{ref7,ref8,ref52,ref53}. Recent advances in neural population
modelling have highlighted the importance of
low-dimensional neural dynamics associated with motor
behaviour \cite{ref13,ref14,ref15,ref16,ref30,ref11,ref12}.
However, extracting these behaviourally relevant
representations becomes increasingly challenging in
chronic intracortical recordings, where neural activity
and recording quality vary over time
\cite{ref17,ref18,ref19}.

Chronic intracortical recordings are affected by neuronal
changes, electrode impedance variations, channel failure
and noise, leading to nonstationarity in neural activity
and recording quality \cite{ref17,ref19}.
Previous studies have sought to mitigate these changes
through robust training, latent-space alignment,
recalibration and invariant representation learning
\cite{ref20,ref21,ref22,ref23,ref24,ref25,ref44,ref45}.
Importantly, the statistical reliability of an
intracortical recording does not necessarily determine
how much movement-related information it retains.
Although spike signals may undergo statistical degradation,
their movement-direction tuning and task-related
population structures may remain relatively stable
\cite{ref14,ref26}.
This distinction motivates an assessment of intracortical
recordings that considers both recording reliability
and behavioural recoverability, allowing neural
restoration to account for the motor information
remaining in degraded recordings.

Generative models provide a means of learning complex
relationships between neural activity and motor behaviour\cite{ref50,ref51}.
Recent diffusion-based approaches have demonstrated the
generation of neural spiking activity conditioned on
movement trajectories and the modelling of
behaviour-related neural dynamics \cite{ref31,ref32}.
For continuous motor decoding, however, neural restoration
requires more than reproducing the statistical distribution
of recorded activity. It also requires preserving
neural responses associated with movement direction,
trajectory dynamics and endpoint states
\cite{ref33,ref34,ref35,ref46,ref47,ref48,ref49}.
Moreover, the internal representations formed during
diffusion denoising contain information that can be
exploited for downstream tasks
\cite{ref36,ref37,ref38,ref39,ref54}.
Previous studies have demonstrated the potential of
feature-level knowledge distillation to transfer
task-related representations between models
\cite{ref40,ref41,ref42,ref43}.
This raises the question of whether motor-related
representations learned during trajectory-conditioned
neural restoration can be transferred to a downstream
decoder to support continuous movement prediction.

Here we propose Quality-Assessed Trajectory-Conditioned
Diffusion Distillation (QTDD), a two-stage framework
for continuous two-dimensional movement trajectory
decoding from intracortical neural signals.
We investigate neural population activity recorded from
the primary motor cortex of non-human primate rhesus macaque
performing an eight-direction centre-out reaching task,
using 512-channel MERF ultraflexible microelectrode arrays
over a period of approximately one year.
QTDD integrates neural signal quality assessment,
trajectory-conditioned neural restoration and
teacher--student representation distillation.
In Stage I, recording reliability and behavioural
recoverability guide the restoration of neural population
activity under movement trajectory conditions.
In Stage II, motor-related representations learned by
the diffusion model are transferred to a downstream
LSTM decoder through feature distillation.
By combining intracortical recordings with controlled
neural simulations, we investigate the preservation
of neural--behavioural structures and changes in
internal representations during neural restoration
and knowledge transfer.
QTDD thus addresses three questions in sequence:
Which degraded neural signals remain usable?
What neural--behavioural structures should a diffusion
model learn?
How can the motor priors formed during diffusion be
transferred to a downstream decoder?

\section{Results}
\label{sec:qtdd_experiments}

\subsection{Intracortical Recordings and Movement-Related Neural Activity}

\begin{figure*}[!t]
\centering
\includegraphics[
    width=0.98\textwidth,
        height=0.75\textheight,keepaspectratio,
    trim=40bp 145bp 20bp 35bp,
    clip
    ]{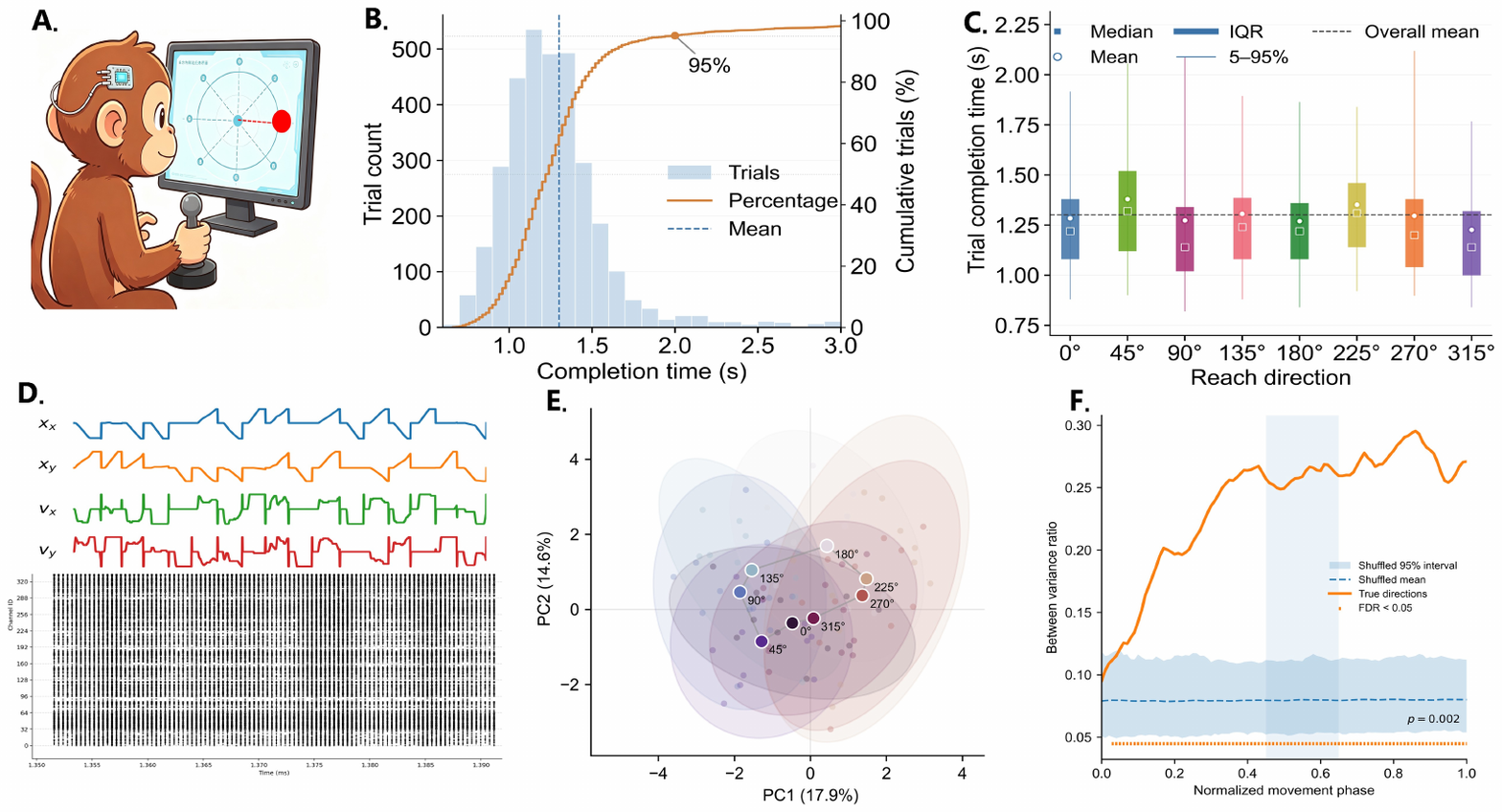}
\caption{\textbf{Data details and simulation experiments.}
\textbf{(A)} Eight-direction centre-out reaching paradigm in a
rhesus macaque, with adjacent reaching directions separated
by $45^\circ$.
\textbf{(B)} Distribution of trial completion times across
63 intracortical recording sessions, with the point
corresponding to 95\% cumulative trial coverage marked.
\textbf{(C)} Binned distributions of completion time for the
eight reaching directions, illustrating the variability
in movement duration across reaching conditions.
\textbf{(D)} A representative temporally aligned
neural--behavioural segment, including two-dimensional
cursor position $(x,y)$, velocity $(v_x,v_y)$, and
simultaneously recorded neural population spike activity.
\textbf{(E)} Synthetic latent neural states corresponding
to different movement directions.
Small dots indicate individual synthetic trials, large
circles indicate the latent centroid of each direction,
and shaded ellipses represent within-direction trial
variability in a common PCA space.
Direction-specific centroids exhibit systematic
displacements while retaining trial-level variability.
\textbf{(F)} Comparison of directional structure in the
synthetic latent population with a shuffled-label null.
The orange curve indicates the between-direction latent
variance ratio under the true direction labels; the blue
dashed line and shaded band indicate the mean and 95\%
interval under shuffled labels, respectively; and the
vertical shaded region marks the predefined mid-movement
interval. The directional structure under the true labels
remains above the shuffled reference after movement onset,
revealing movement-dependent organization of the simulated
latent neural states.}
\label{fig:qtdd_data_simulation}
\end{figure*}
We collected intracortical spike signals from non-human primate rhesus macaque. The animal was implanted with eight 128-channel flexible microelectrode arrays in the primary motor cortex (M1) and dorsal premotor cortex (PMd), providing a total of 1,024 recording channels. In this study, we analysed neural activity from 512 of these recording channels. During the behavioural experiments, the macaque operated a planar joystick to control a two-dimensional cursor on a screen (Fig.~\figref{fig:qtdd_data_simulation}{A}). At the beginning of each trial, the cursor was reset to the centre of the screen. Following a randomised delay, the macaque was cued to reach one of eight radially distributed peripheral targets, with adjacent directions separated by $45^\circ$. Target locations were selected pseudorandomly with equal probability, and successful target acquisition within 3~s was rewarded with liquid. Intracortical neural signals were acquired during task execution using the TRODES electrophysiological recording system (SpikeGadgets). The recorded signals were digitised and bandpass filtered, and neural spiking activity was extracted through threshold-crossing detection. The acquisition protocol used a detection threshold of $22~\mu\mathrm{V}$ based on waveform signal-to-noise characteristics. The dataset contains 63 sessions spanning approximately one year, with approximately 70 valid trials in most sessions. The distribution of trial completion times and its cumulative coverage are shown in Fig.~\figref{fig:qtdd_data_simulation}{B}, while Fig.~\figref{fig:qtdd_data_simulation}{C} presents the completion-time distributions across the eight movement directions. Together, these measurements characterize the temporal variability of the reaching behavior represented in the recordings.

We converted neural spikes into continuous firing-rate representations. Spike counts were grouped into 20-ms bins, smoothed using a Gaussian kernel with $\sigma=60~\mathrm{ms}$, converted to firing rates, and transformed using $\log(1+r)$ to compress their dynamic range. Fig.~\figref{fig:qtdd_data_simulation}{D} shows a representative temporally aligned neural--behavioral segment, illustrating continuous changes in cursor position and velocity together with neural population activity. This alignment allows movement-dependent neural responses to be examined alongside the evolving behavioral trajectory. The movement variables used in this study, including position, velocity, movement phase, eight-direction coding, target proximity, and local curvature, were derived from the recorded cursor trajectories.

To complement the real recordings and investigate movement-related latent neural states, we constructed a trajectory-conditioned latent-dynamics point-process simulator. We generated 10 synthetic sessions, each containing 96 trials, with balanced coverage of the eight reaching directions. Behavioral trajectories were generated using center-out minimum-jerk reaching, with variations in movement duration, target distance, trajectory curvature, and endpoint behavior. In this system, behavioral variables drive low-dimensional neural states through a recurrent dynamical process:

\begin{equation}
\label{eq:qtdd_sim_latent_dynamics}
\mathbf z_t
=\rho_s\mathbf z_{t-1}
+\lambda_u\phi(\mathbf y_t)
+\boldsymbol\epsilon_t^z
\end{equation}

Here, $\phi(\mathbf y_t)$ contains movement-related variables, including $\sin\theta_t$, $\cos\theta_t$, normalized speed, endpoint state, and curvature. The recurrent coefficient $\rho_s$ and stochastic perturbations vary with synthetic-session quality, allowing the simulated neural dynamics to exhibit both movement dependence and trial-level variability. The latent states are subsequently projected into neuron-specific firing-rate responses:

\begin{equation}
\label{eq:qtdd_sim_neuron_rate}
\begingroup
\medmuskip=0mu
\thickmuskip=0mu
\thinmuskip=2mu
r_{n,t}^{\mathrm{sim}}
\!=\!8\operatorname{SP}\!\bigl[
b_n+g_n^{\mathrm{dir}}
\cos\!(\theta_t\!-\!\theta_n^{\mathrm{PD}})
\!+\!\boldsymbol{\beta}_n^{\mathsf T}\mathbf{k}_t
\!+\!\mathbf{w}_n^{\mathsf T}\mathbf{z}_t
\!+\!d_{n,t}
\bigr]
\endgroup
\end{equation}

Here, $\operatorname{SP}(x)=\log(1+e^x)$ denotes the Softplus function, $\mathbf{k}_t$ contains explicit movement variables, and $d_{n,t}$ represents slow-timescale drift and trial-level variability. This construction combines neuron-specific direction tuning with movement-dependent population dynamics. To reproduce the over-dispersion and sparsity of neural spike counts, continuous firing rates were converted into discrete observations using a Gamma--Poisson mixture with a Negative-Binomial distribution ($\vartheta=4.0$) and a zero-inflation probability of 0.02. A standard Poisson observation model was also constructed as a control.

We next examined whether the simulated movement conditions formed reproducible structures in latent neural population activity. Fig.~\figref{fig:qtdd_data_simulation}{E} shows the latent states corresponding to the eight reaching directions within the predefined mid-movement interval. The direction-specific centroids occupied distinct regions of a common PCA space, while the individual trials retained within-direction variability. This organization indicates that movement direction systematically influences the simulated latent population states . We further quantified the between-direction latent variance ratio throughout movement and compared it with a shuffled-label null distribution obtained by randomly permuting trial direction labels (Fig.~\figref{fig:qtdd_data_simulation}{F}). The directional structure under the true labels remained above the shuffled reference after movement onset, with a clear separation during the predefined mid-movement interval. Representative direction-tuning profiles further illustrated the diversity of preferred directions and firing-rate responses within the simulated neural populations (Extended Data Fig.~\ref{fig:qtdd_extended_tuning}). Together, these analyses demonstrate that the simulator produces time-evolving latent population structures consistently associated with movement conditions, establishing a controlled basis for the subsequent neural restoration and representation analyses.


\subsection{Continuous movement trajectory decoding}

\label{subsec:qtdd_continuous_decoding}

\begin{figure*}[!t]
    \centering
    \includegraphics[
    width=0.98\textwidth,
        height=0.80\textheight,keepaspectratio,
    trim=40bp 130bp 40bp 30bp,
    clip
    ]{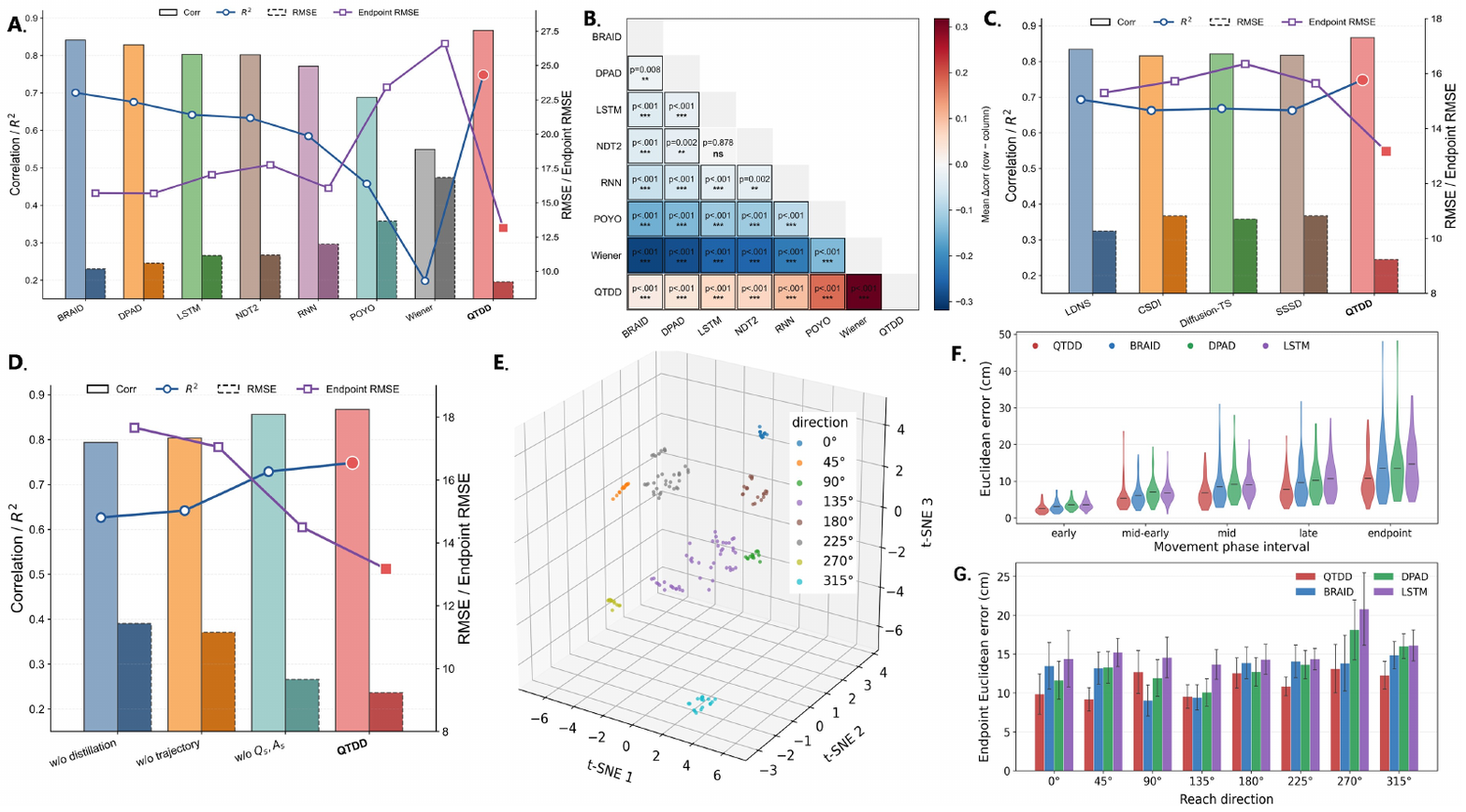}
\caption{\textbf{Model decoding performance for movement
trajectories.}
\textbf{(A)} Comparison of QTDD with representative neural
decoding models, including BRAID, DPAD, LSTM, NDT2, RNN,
POYO, and Wiener, across 50 retained intracortical
recording sessions.
The light-coloured bars and blue lines represent
correlation and $R^2$, respectively, whereas the
dark-coloured bars and purple lines represent RMSE
and Endpoint RMSE.
QTDD achieved a correlation of 0.8671 and an $R^2$
of 0.7482, with an RMSE of 9.23 and an Endpoint RMSE
of 13.17.
\textbf{(B)} Pairwise comparison of trajectory correlations
using two-sided Wilcoxon signed-rank tests with Holm
correction for multiple comparisons.
The colour scale represents the mean correlation difference
between the row and column models.
*, **, and *** indicate adjusted $p<0.05$, $p<0.01$,
and $p<0.001$, respectively.
\textbf{(C)} Comparison of decoding performance among
diffusion models, including LDNS, CSDI, Diffusion-TS,
and SSSD. QTDD achieved the highest mean correlation
and the lowest mean endpoint error among the evaluated
diffusion-based configurations.
\textbf{(D)} Ablation experiments on QTDD, including
w/o distillation, w/o trajectory, and w/o $Q_s,A_s$.
Removing feature distillation produced the largest
reduction in correlation among the three ablated
configurations shown.
\textbf{(E)} Three-dimensional t-SNE visualization of
learned QTDD representations for the eight reaching
directions, showing partially separated direction-dependent
clusters.
\textbf{(F)} Distributions of Euclidean position errors for
QTDD, BRAID, DPAD, and LSTM across five movement phases:
early, mid-early, mid, late, and endpoint.
Position errors generally increase towards movement
endpoints, where QTDD exhibits comparatively lower errors.
\textbf{(G)} Mean endpoint Euclidean errors of the four
models across the eight reaching directions.
QTDD achieves lower mean endpoint errors in most reaching
directions, illustrating its performance across different
movement geometries.}
    \label{fig:qtdd_decoding}
\end{figure*}

Using the intracortical recordings obtained during the
rhesus macaque reaching task, we evaluated continuous movement
trajectory decoding with QTDD and seven representative
neural decoding methods (Fig.~\figref{fig:qtdd_decoding}{A}). The baseline
methods included BRAID~\cite{ref35}, DPAD~\cite{ref34}, LSTM,
NDT2~\cite{ref9}, RNN, POYO~\cite{ref10}, and Wiener. The
selected evaluation metrics were correlation, $R^2$, RMSE, and
Endpoint RMSE. QTDD achieved the best performance on all four
metrics: correlation and $R^2$ reached 0.8671 and 0.7482,
respectively, while RMSE and Endpoint RMSE decreased to 9.23 and
13.17, respectively. Compared with the best-performing SOTA
models, including BRAID, correlation and $R^2$ improved by
3\%--6.8\%, while RMSE and Endpoint RMSE decreased by
9.2\%--16.1\%. Notably, QTDD showed the most pronounced
improvement in Endpoint RMSE. This indicates that our method has a significant advantage in decoding challenging regions, such as trajectory endpoints.To examine whether these improvements were stable, we performed
two-sided Wilcoxon signed-rank tests on the correlation of each
model and applied the Holm method to correct for multiple
comparisons (Fig.~\figref{fig:qtdd_decoding}{B}). The significance
analysis in Fig.~\figref{fig:qtdd_decoding}{B} shows that QTDD has a
significant advantage in movement decoding ($p<0.001$).
To examine whether this performance is related to the
trajectory-constrained diffusion model, we compared Stage II
decoding performance under different diffusion models
(Fig.~\figref{fig:qtdd_decoding}{C}). The baseline models included
LDNS~\cite{ref31}, CSDI~\cite{ref27},
Diffusion-TS~\cite{ref29}, and SSSD~\cite{ref28}.
QTDD improved correlation and $R^2$ by approximately 4.0\% and
7.9\%, respectively, and reduced overall RMSE and Endpoint RMSE
by approximately 10.1\% and 13.9\%, respectively. This indicates
that QTDD uses continuous movement trajectories as conditions to
directly constrain neural restoration, enabling the neural
representations learned by the diffusion model to remain aligned
with the current movement state. These results show
that behavior-related neural structures in neural activity also
play an important role in continuous movement trajectory decoding.

\begin{figure*}[!t]
    \centering
    \includegraphics[
    width=0.98\textwidth,
        height=0.78\textheight,keepaspectratio,
    trim=45bp 50bp 40bp 35bp,
    clip
    ]{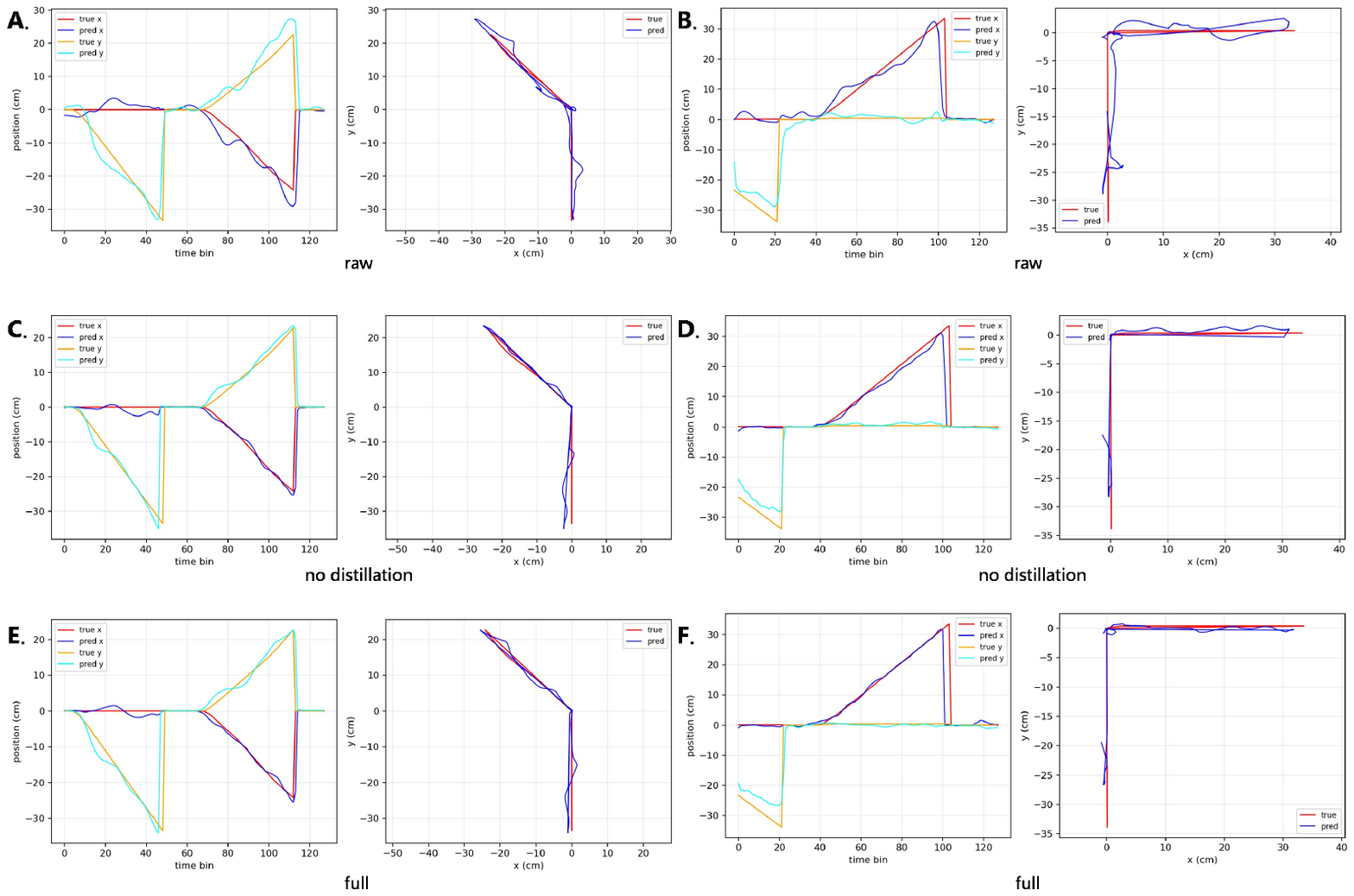}
\caption{\textbf{Representative reconstruction of continuous
movement trajectories under different decoding configurations.}
\textbf{(A,B)} Ground-truth and predicted trajectories
obtained using the raw neural-input decoding configuration
for two representative reaching trials recorded during
the rhesus macaque experiment.
\textbf{(C,D)} Corresponding trajectories reconstructed
by the model without feature distillation.
\textbf{(E,F)} Trajectories reconstructed by the complete
QTDD framework.
In each panel, the left plot shows the temporal variations
of ground-truth and predicted horizontal and vertical
positions, while the right plot compares the corresponding
movement paths in the two-dimensional $x$--$y$ plane.
Panels A, C, and E correspond to the same reaching trial,
whereas panels B, D, and F correspond to a second reaching
trial.The complete QTDD framework closely follows the
reference movement geometry in several trajectory
segments, including oblique movements, direction
transitions, and target-proximal regions.}
\label{fig:qtdd_trajectory}
\end{figure*}

We further sought to determine which components contributed most
to the performance gains. We separately ablated trajectory
conditions, quality-aware modulation, and feature distillation
(Fig.~\figref{fig:qtdd_decoding}{D}). The results show that the
complete QTDD outperformed all three ablated variants. Removing
the feature distillation module resulted in the largest
performance degradation, with correlation decreasing from 0.8671
to 0.7935. This result is consistent with the observation in
Fig.~\figref{fig:qtdd_decoding}{C}. In Fig.~\figref{fig:qtdd_decoding}{C},
all diffusion methods achieved correlations above 0.8,
outperforming most baseline models in Fig.~\figref{fig:qtdd_decoding}{A}.
This indicates that distillation of motor representation knowledge
within the model plays an important role. Both results show that
the value of trajectory-conditioned diffusion lies not only in
improving neural activity itself, but more importantly in enabling
the high-level motor-neural representations formed during the
diffusion process to contribute to continuous movement decoding.
Removing trajectory conditions shows that movement constraints
determine whether the diffusion model can preserve the
correspondence between neural activity and the current movement
state. Removing quality modulation shows that the way neural
information of different quality is used can also provide a
certain performance gain. Fig.~\figref{fig:qtdd_decoding}{D}
demonstrates that the high-level neural representations learned
by QTDD in Stage I need to sufficiently fit the movement
constraints and can play an important role in LSTM decoding.

To further investigate whether the learned neural representations retain movement-related information, we performed three-dimensional t-SNE visualization of QTDD's hidden features across the eight reaching directions (Fig.~\figref{fig:qtdd_decoding}{E}). The resulting embedding exhibited a clear direction-dependent organization, with samples from different reaching directions forming partially separated clusters in the low-dimensional space. These observations indicate that the learned representations preserve discriminative information related to movement direction, complementing the decoding improvements observed in the preceding experiments. 

\subsection{Decoding of local trajectory dynamics}
\label{subsec:qtdd_endpoint_decoding}

To characterize the temporal variation in decoding errors during rhesus macaque reaching, we divided each movement trajectory into five phases: early, mid-early, mid, late, and endpoint (Fig.~\figref{fig:qtdd_decoding}{F}). The distributions of Euclidean position errors revealed distinct phase-dependent characteristics. Position errors were relatively small during the early movement phase and gradually increased as movement progressed, with the endpoint phase exhibiting the largest errors and greater variability across trials. Compared with BRAID, DPAD, and LSTM, QTDD generally maintained lower position errors throughout the movement process, with particularly favorable error distributions during the later and endpoint phases. These results highlight the difficulty of reconstructing target-proximal movements and indicate that the decoding improvements achieved by QTDD extend to local trajectory reconstruction.We further investigated whether the endpoint decoding performance was consistent across different reaching directions (Fig.~\figref{fig:qtdd_decoding}{G}). The endpoint Euclidean errors varied across the eight movement directions, indicating that the difficulty of target-proximal trajectory reconstruction depended on movement geometry. QTDD achieved the lowest mean endpoint error in most reaching directions, although the relative performance of the models differed for individual directions, particularly at $90^\circ$. The largest endpoint errors among the comparison models were observed for several directions, including $270^\circ$, whereas QTDD maintained comparatively lower errors. These observations suggest that the overall reduction in Endpoint RMSE was supported by improvements across multiple reaching directions.

To further examine how these decoding differences are reflected in actual movement reconstruction, we visualized two representative cursor trajectories recorded during the rhesus macaque reaching task under three decoding configurations: raw neural-input decoding, the model without feature distillation, and the complete QTDD framework. For each reaching example, we compared the temporal evolution of the horizontal and vertical positions and the reconstructed movement path in the two-dimensional $x$--$y$ plane. The two examples exhibited different trajectory geometries, including oblique movement segments, sharp changes in position, and approximately orthogonal movement transitions.In the first example (Fig.~\hyperref[fig:qtdd_trajectory]{\ref*{fig:qtdd_trajectory}A,C,E}), the raw-input decoder reproduced the overall movement direction but exhibited noticeable deviations in the later part of the trajectory, including local overshooting and departures from the reference path. Removing feature distillation reduced some of these deviations, while the complete QTDD framework more closely followed the major position changes and the geometry of the reference trajectory. In the second example (Fig.~\hyperref[fig:qtdd_trajectory]{\ref*{fig:qtdd_trajectory}B,D,F}), the movement involved an extended horizontal displacement and a pronounced vertical segment. The raw-input prediction showed additional fluctuations and local deviations along the reconstructed path, whereas the complete configurations produced trajectories that more closely followed the principal movement geometry. The complete QTDD predictions retained the main turning structure and showed improved local correspondence with the reference trajectory in several movement segments.


\subsection{Preservation of movement information}

\label{subsec:qtdd_quality_repair}

\begin{figure*}[!t]
    \centering
    \includegraphics[
    width=0.98\textwidth,
        height=0.70\textheight,keepaspectratio,
    trim=30bp 30bp 300bp 30bp,
    clip
    ]{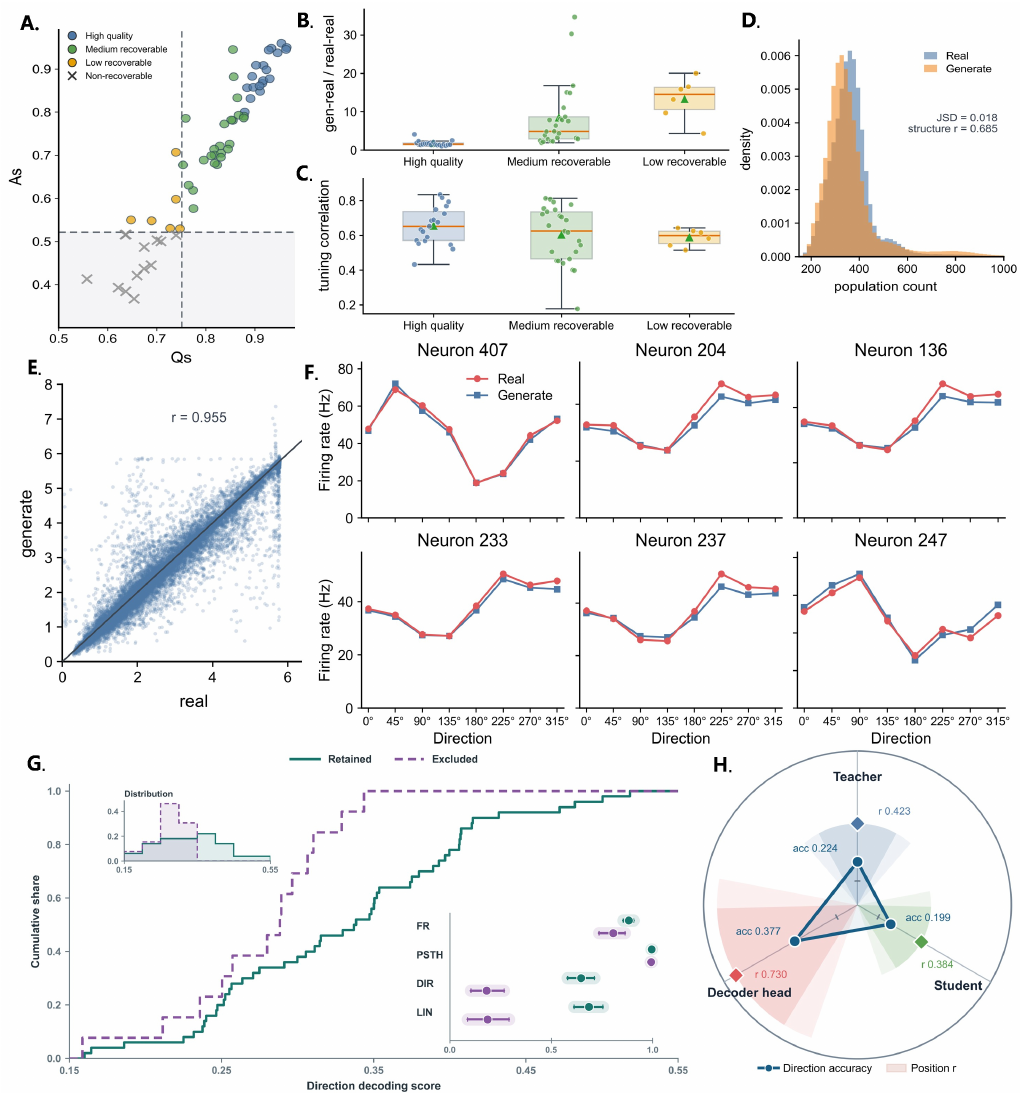}
    \caption{\textbf{Quality-aware neural restoration and analysis
of motor-related diffusion representations.}
\textbf{(A)} Classification space constructed from the
recording quality score $Q_s$ and behavioural recoverability
score $A_s$ across 63 intracortical recording sessions,
with dashed lines indicating the predefined thresholds.
The quality stratification retained 50 sessions and
excluded 13 sessions.
\textbf{(B)} Relative deviations between diffusion-generated
and real neural responses across three recording-quality
levels, normalized by the variability within real recordings.
The relative deviation increases as recording quality
decreases.
\textbf{(C)} Direction-tuning correlations between real and
diffusion-generated neural activity across the three
quality levels. Despite larger restoration deviations,
low-quality recoverable recordings retain movement-related
direction-tuning structure.
\textbf{(D)} Population-count distributions of real and
diffusion-generated neural activity, showing substantial
distributional overlap with a Jensen--Shannon divergence
of 0.018 and a structural correlation of $r=0.685$.
\textbf{(E)} Correspondence between real and
diffusion-generated mean firing rates of individual
neural units after logarithmic transformation,
with a Pearson correlation of $r=0.955$.
\textbf{(F)} Direction-tuning curves of six representative
neurons across eight reaching directions.
Red and blue curves represent real and diffusion-generated
responses, respectively.
The restored responses generally reproduce the major
peaks, troughs, and direction-dependent variations
observed in the recorded neural activity.
\textbf{(G)} Cumulative distributions of direction-decoding
scores on held-out trials for retained ($n=50$) and
excluded ($n=13$) recording sessions.
The insets show the corresponding score distributions
and four quality components: firing-rate stability (FR),
PSTH repeatability (PSTH), direction tuning (DIR), and
linear readout (LIN).
Retained recordings exhibit higher direction-decoding
scores, with particularly pronounced differences in
direction tuning and linear readout.
\textbf{(H)} Motor-related information at three representation
stages: Teacher, Student, and Decoder head.
Circular markers indicate direction-decoding accuracy,
while diamond markers and shaded sectors represent
position correlation.
Direction-decoding accuracy and position correlation
reach 37.7\% and 0.730, respectively, at the decoder head,
illustrating changes in the accessibility of motor-related
information across representation stages.}
\label{fig:qtdd_quality_repair}
\end{figure*}

 We divided all 63 recording sessions according to the predefined thresholds of the quality score $Q_s$ and recoverability score $A_s$ (Fig.~\figref{fig:qtdd_quality_repair}{A}). All sessions were classified into four categories: high-quality diffusion sources, medium-quality recoverable recordings, low-quality recoverable recordings, and non-recoverable recordings. Finally, 13 sessions classified as non-recoverable were excluded, leaving 50 sessions for subsequent evaluation. To examine whether this stratification corresponds to the difficulty of neural restoration, we calculated the deviation between diffusion-generated and real neural responses for the three remaining categories, using the within-real-data variability as a reference (Fig.~\figref{fig:qtdd_quality_repair}{B}). The relative deviation tended to increase progressively as recording quality decreased, indicating that $Q_s$ and $A_s$ characterize recordings with different levels of restoration difficulty. We further calculated the direction-tuning correlations between real and diffusion-generated neural activity under different quality levels (Fig.~\figref{fig:qtdd_quality_repair}{C}). Although low-quality recoverable recordings exhibited larger relative deviations, their direction-tuning correlations remained comparable to those observed at higher quality levels. This observation suggests that statistical degradation does not necessarily eliminate movement-related neural structures, providing a basis for the selective restoration and utilization of low-quality intracortical recordings.

\begin{figure*}[!t]
    \centering
    \includegraphics[
    width=0.98\textwidth,
        height=0.62\textheight,keepaspectratio,
    trim=1bp 30bp 160bp 20bp,
    clip
    ]{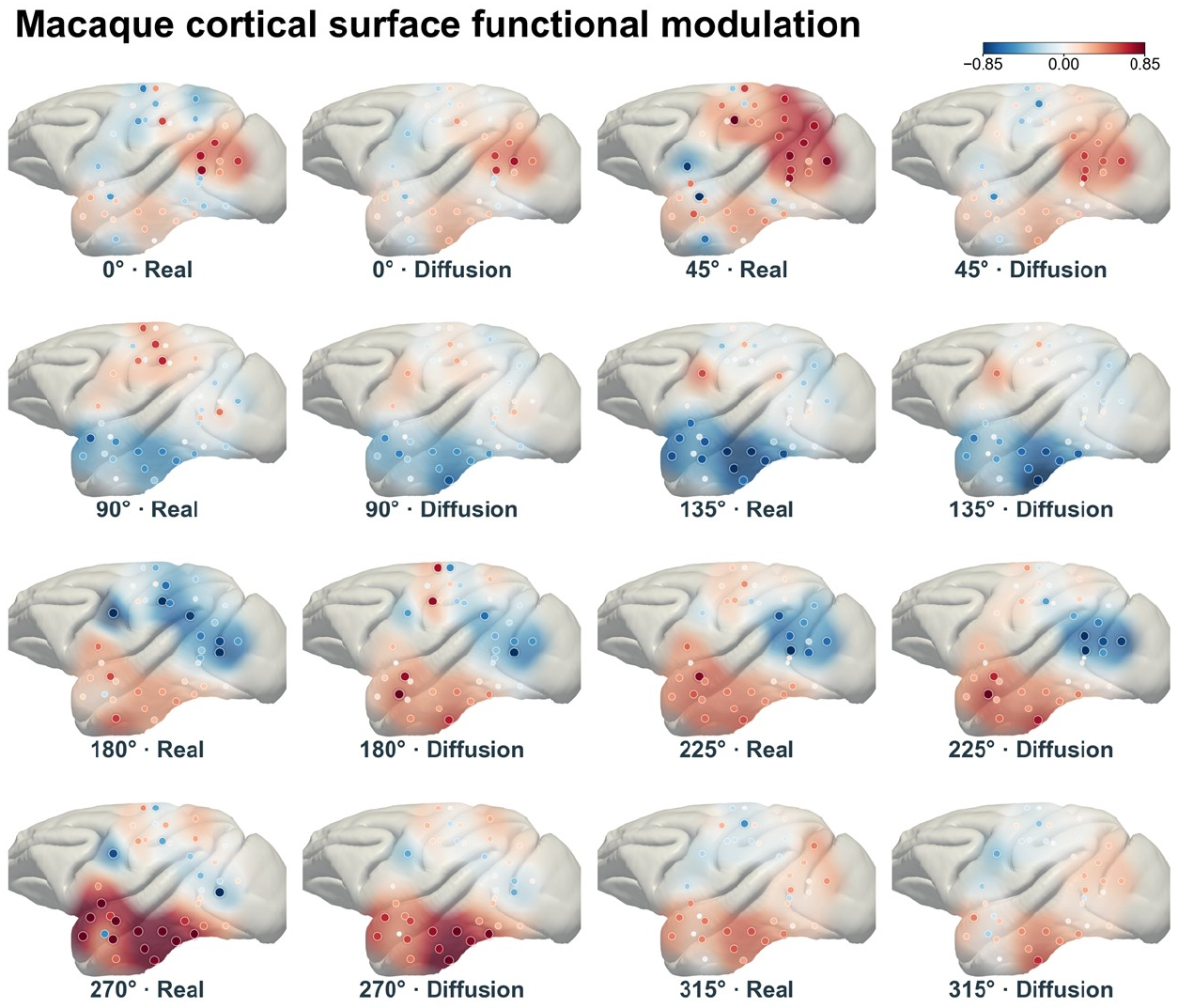}
    \caption{\textbf{Direction-dependent modulation of real
and diffusion-restored neural population activity
visualized on a rhesus macaque cortical surface.}
Paired cortical-surface maps compare real neural
responses (Real) and diffusion-restored responses
(Diffusion) across eight reaching directions
($0^\circ$, $45^\circ$, $90^\circ$, $135^\circ$,
$180^\circ$, $225^\circ$, $270^\circ$, and $315^\circ$).
Red and blue indicate positive and negative modulation,
respectively, with a common colour scale ranging
from $-0.85$ to $0.85$.
Circular markers indicate the sampling locations
used for visualization.
The recorded neural population exhibits heterogeneous
modulation patterns across different movement directions.
The diffusion-restored responses reproduce several
prominent direction-dependent patterns, including
negative modulation at $90^\circ$ and $135^\circ$
and positive modulation at $270^\circ$.
These visualizations illustrate the correspondence
between real and restored population response patterns
under different movement conditions.}
    \label{fig:qtdd_brain}
\end{figure*}

To further investigate the behavioral information retained in recordings with different recoverability levels, we compared the direction-decoding performance and quality components of the 50 retained and 13 excluded sessions (Fig.~\figref{fig:qtdd_quality_repair}{G}). Direction readout on held-out trials showed that the score distribution of the retained recordings shifted toward higher decoding values relative to that of the excluded recordings. Further analysis of the four quality components revealed relatively small differences in firing-rate stability and nearly identical PSTH repeatability between the two groups. In contrast, the retained recordings exhibited substantially higher direction-tuning and linear-readout scores. These observations reveal an important distinction between the statistical consistency of neural activity and the availability of movement-related information. Neural recordings with similar statistical characteristics may differ considerably in their behavioral information content. 

\subsection{Restoration of direction-dependent neural population activity}

To examine whether the trajectory-conditioned diffusion model in Stage I learned the structure of real neural activity, we calculated the population-count distributions of real and diffusion-generated neural activity (Fig.~\figref{fig:qtdd_quality_repair}{D}). The two distributions overlapped substantially over their main ranges, with a Jensen--Shannon divergence of 0.018. The structural correlation between real and generated neural activity was $r=0.685$. Together, these results indicate that Stage I reproduces the major statistical characteristics of neural population activity while retaining correspondence with real neural responses. We further constructed paired scatter points from the mean firing rates of individual neural units in the real data and diffusion outputs, and applied a logarithmic transformation to examine their correspondence (Fig.~\figref{fig:qtdd_quality_repair}{E}). The correspondence between real and diffusion-generated neural responses exhibited a high Pearson correlation of 0.955. This indicates that the Stage I diffusion module largely preserves the relative firing-rate structure 	among neural units in the recorded population.

To examine whether diffusion restoration retained neural structures related to the motor task, we selected six representative neural units with relatively high direction-tuning strength. We then calculated the mean firing rates of real and diffusion-generated activity across eight reaching directions and constructed direction-tuning curves (Fig.~\figref{fig:qtdd_quality_repair}{F}). The results show that the diffusion-restored curves of the six neural units generally followed changes in real neural responses across movement directions. The diffusion-generated results reconstructed high firing responses in preferred directions relatively well while preserving reduced responses in non-preferred directions. Despite differences in response magnitude for individual neural units, the major peaks, troughs, and direction-dependent variations of the tuning curves were largely retained. This indicates that Stage I diffusion learns not only firing-rate distributions but also neural response patterns coupled with behavioral variables.

Beyond the direction-tuning characteristics of individual neural units, we further investigated movement-dependent modulation at the neural population level. To visualize the organization of neural responses across movement conditions, we mapped the direction-specific modulation of recorded neural activity onto a common rhesus macaque cortical surface (Fig.~\ref{fig:qtdd_brain}). The real neural activity exhibited distinct patterns of positive and negative modulation across the eight reaching directions. For example, the $45^\circ$ and $270^\circ$ directions were associated with pronounced positive modulation in different parts of the displayed surface, whereas the $90^\circ$ and $135^\circ$ directions exhibited stronger negative modulation. These direction-dependent changes were reflected not only in modulation magnitude but also in the relative distribution of positive and negative responses.

We subsequently examined whether these direction-dependent population response patterns could be retained through trajectory-conditioned diffusion restoration. Comparisons between real and diffusion-restored neural activity showed substantial correspondence in the major modulation patterns across the eight reaching directions (Fig.~\ref{fig:qtdd_brain}). In particular, the restored activity retained the prominent negative modulation observed at $90^\circ$ and $135^\circ$, as well as the strong positive modulation associated with the $270^\circ$ direction. Particularly at $45^\circ$ and $180^\circ$, the principal direction-dependent response patterns were largely preserved. This observation suggests that trajectory-conditioned diffusion restoration can reproduce neural population response patterns associated with different movement conditions.

\subsection{Transfer of motor-related neural representations}

The purpose of Stage II is to transfer the high-level movement information learned by the diffusion teacher model in Stage I to a low-dimensional decoder. To investigate this mechanism, we separately froze the diffusion teacher representations, the distilled student representations, and the final representations of the decoder head, and used probes to read out direction and position information (Fig.~\figref{fig:qtdd_quality_repair}{H}). The Teacher representations achieved a direction-decoding accuracy of 22.4\% and a position correlation of 0.423. In the distilled Student representations, direction accuracy and position correlation decreased to 19.9\% and 0.384, respectively. However, in the final Decoder head representations, direction-decoding accuracy increased to 37.7\%, and position correlation reached $r=0.730$. These changes suggest that the transfer of diffusion representations does not simply reproduce the information organization of the Teacher. Instead, motor-related neural information may undergo compression and subsequent reorganization during student encoding and downstream trajectory decoding, resulting in representations more suitable for continuous movement regression. The component ablation in Fig.~\figref{fig:qtdd_decoding}{D} further examines the contribution of this representation-transfer strategy to the decoding performance of QTDD.


\subsection{Neural restoration under controlled movement interventions}

\label{subsec:qtdd_sim_structure}
\begin{figure*}[!t]
    \centering
    \includegraphics[
    width=0.98\textwidth,
        height=0.62\textheight,keepaspectratio,
    trim=30bp 40bp 100bp 40bp,
    clip
    ]{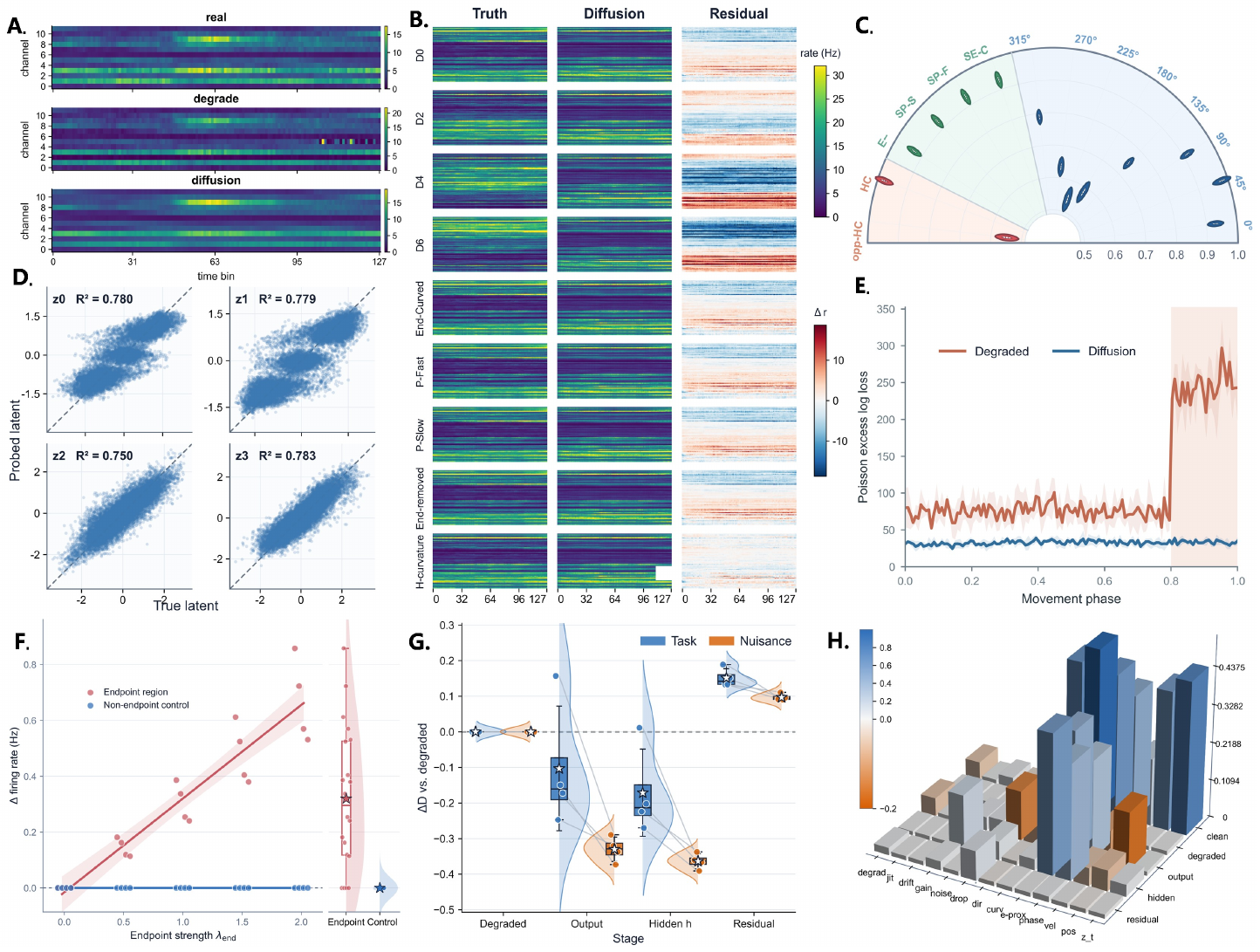}
    \caption{\textbf{Experiments on motor-neural structure
in the simulation system.}
\textbf{(A)} Heatmaps of the simulated ground-truth,
degraded, and diffusion-restored neural population
activity under the same movement condition.
Diffusion restoration reproduces major firing-rate
patterns disrupted by artificial degradation.
\textbf{(B)} Heatmaps of the simulated ground truth,
diffusion-restored activity, and corresponding
residuals under different counterfactual trajectory
conditions, including changes in movement direction,
speed, endpoint state, and curvature.
\textbf{(C)} Polar plot of neural response relationships
after changing trajectory conditions in the simulator.
The radial position indicates the correlation between
simulated and diffusion-generated responses, while the
extent of each marker reflects the difference between
the overall neural response correlation and the mean
neuron-wise response correlation.
The degree of response correspondence varies across
movement conditions, reflecting differences in
restoration difficulty.
\textbf{(D)} Linear probing of four latent-state
coordinates using the hidden representations of the
diffusion teacher network.
The corresponding $R^2$ values for $z_0$, $z_1$,
$z_2$, and $z_3$ are 0.780, 0.779, 0.750, and 0.783,
respectively, revealing linearly accessible information
about the simulated latent neural dynamics.
\textbf{(E)} Poisson excess log loss of degraded and
diffusion-restored neural activity across the normalized
movement phase.
The shaded region from 0.8 to 1.0 highlights the terminal
movement interval, during which the loss of degraded
activity increases sharply while that of restored
activity remains comparatively stable.
\textbf{(F)} Selective test of endpoint-strength
interventions in the simulator.
The left panel shows the firing-rate changes, regression
line, and confidence interval, while the right panel
shows the corresponding marginal distributions.
Endpoint-related responses increase with the intervention
strength, whereas non-endpoint control responses remain
close to zero change.
\textbf{(G)} Paired representation shifts induced by
task-related and degradation-related interventions at
different restoration stages.
Blue indicates task interventions, and orange indicates
nuisance interventions.
Half-violin plots, boxplots, individual observations,
and star markers summarize the distributions and
central tendencies.
Degradation-related representation shifts exhibit
greater compression than task-related shifts in the
diffusion outputs and hidden representations.
\textbf{(H)} Three-dimensional visualization of
variable-specific information across clean inputs,
degraded inputs, diffusion outputs, hidden
representations, and restoration residuals.
Information gain $\Delta S$ is evaluated relative
to the degraded input, with blue indicating information
enhancement ($\Delta S>0$) and orange indicating
information suppression ($\Delta S<0$).
Movement-phase and endpoint-related information are
retained or enhanced in the diffusion representations,
illustrating the differential organization of
movement-related and degradation-related information
during neural restoration.}
\label{fig:qtdd_sim_structure}
\end{figure*}

To complement the neural population analyses in rhesus macaque M1, we constructed a controlled neural simulation system with accessible latent states and predefined neural degradation processes. We manually controlled interventions on movement conditions, neural tuning parameters, and degradation factors in the simulator to analyze the trajectory-conditioned restoration, latent-state encoding, and representation learning mechanisms of QTDD. We compared the simulated ground truth, the degraded values obtained after applying channel loss, gain changes, drift, noise, and temporal perturbations, and the diffusion-restored values from Stage I. Fig.~\figref{fig:qtdd_sim_structure}{A} shows heatmaps of ground-truth, degraded, and diffusion-restored population activity under the same trajectory, latent state, and neuron parameters. The results show that artificial degradation can disrupt the temporal structure and firing patterns of some neural channels. The neural activity bands and their temporal changes reappear in the Stage I diffusion-restored activity, which closely follows the simulated ground truth in its overall temporal structure.We further compared diffusion restoration with
conventional Gaussian smoothing across simulated recording sessions (Extended Data Fig.~\ref{fig:qtdd_extended_restoration}). The trajectory-conditioned diffusion model achieved lower reconstruction RMSE than Gaussian smoothing across all sessions, illustrating the potential of behavioural conditioning for restoring degraded neural population activity.

We constructed counterfactual trajectory interventions by changing trajectory conditions in the simulator, including movement direction, path speed, endpoint state, and curvature. We used the counterfactual behavioral conditions as inputs to the Stage I trajectory-conditioned diffusion model to examine whether changes in movement conditions could be reflected in the restored neural population responses. We compared the simulated ground truth, diffusion-restored results, and their residuals neuron by neuron under different counterfactual conditions (Fig.~\figref{fig:qtdd_sim_structure}{B}). The results show that diffusion restoration can reproduce the main high- and low-firing patterns and their time-varying population structure under different trajectory conditions, whereas the residual errors are concentrated mainly in some trajectory-sensitive neurons and specific time intervals.To further quantify the correspondence between diffusion-generated and simulated responses, we analyzed their correlations under different counterfactual trajectory conditions (Fig.~\figref{fig:qtdd_sim_structure}{C}). The blue region indicates eight reaching-direction interventions, the green region indicates trajectory interventions related to speed and endpoint state, and the pink region indicates curvature-related interventions. The radial position in the polar coordinates indicates the correlation between the two responses, while the extent of each marker reflects the difference between the overall neural response correlation and the mean neuron-wise response correlation. Most movement directions and trajectory conditions maintained relatively high response correlations. In particular, some curvature-related interventions and reaching directions exhibited lower response correlations than others, revealing differences in restoration difficulty across movement geometries. These results indicate that the Stage I diffusion model can reproduce major neural response structures with neuron specificity and temporal dependence under different trajectory conditions.

To further quantify neural restoration quality across different movement phases, we calculated the Poisson excess log loss of degraded and diffusion-restored neural activity throughout the normalized trajectory (Fig.~\figref{fig:qtdd_sim_structure}{E}). Compared with the degraded neural activity, the diffusion-restored activity maintained a substantially lower loss throughout the movement process. Notably, the loss of degraded neural activity increased sharply during the terminal movement interval, corresponding to normalized movement phases from 0.8 to 1.0, whereas the diffusion-restored activity maintained a relatively stable error profile. This difference was particularly pronounced near movement endpoints, indicating that diffusion restoration can recover neural activity under substantial phase-dependent degradation.

As shown in Fig.~\figref{fig:qtdd_decoding}{F,G} and Fig.~\ref{fig:qtdd_trajectory}, QTDD showed particularly favorable decoding performance near movement endpoints. The restoration results in Fig.~\figref{fig:qtdd_sim_structure}{E} further revealed pronounced differences between degraded and diffusion-restored neural activity during the terminal movement phase. To investigate the neural encoding characteristics associated with this movement phase, we manually adjusted the endpoint-related encoding strength $\lambda_{\mathrm{end}}$ over multiple intervention levels ranging from weak to strong. For intervention levels varying from 0 to 2.0, we calculated the firing-rate changes in endpoint-sensitive neural regions and non-endpoint control regions relative to $\lambda_{\mathrm{end}}=0$, respectively (Fig.~\figref{fig:qtdd_sim_structure}{F}). As $\lambda_{\mathrm{end}}$ increased, endpoint-related neural responses exhibited an approximately monotonic increase, while the non-endpoint control region remained close to zero change. The marginal distributions on the right further show that the range of changes in endpoint-related responses was substantially larger than that in the non-endpoint control. These results reveal the selective modulation of endpoint-associated neural activity under controlled changes in endpoint encoding strength.

\subsection{Latent neural dynamics and task-related information in diffusion representations}

The observable latent neural states in the simulator can be used directly to examine the information contained in the internal representations of the diffusion teacher. We extracted temporally aligned features from the hidden representations of the diffusion teacher network and used linear probes to predict the four latent-state coordinates $z_0$, $z_1$, $z_2$, and $z_3$, respectively. We then calculated $R^2$ between the predictions and simulated ground truth (Fig.~\figref{fig:qtdd_sim_structure}{D}). $z_0$ and $z_1$ are driven by $\sin\theta$ and $\cos\theta$ of the trajectory direction, respectively; $z_2$ is driven by normalized speed, and $z_3$ is driven by the endpoint state. The $R^2$ values for the four latent dimensions reached 0.780, 0.779, 0.750, and 0.783, respectively, and the predictions were generally distributed near the identity line. These latent-state readouts reveal a correspondence between the internal diffusion representations and the neural dynamics specified by the simulator.

Having identified latent neural dynamics in the diffusion representations, we further investigated which movement-related information was retained during neural restoration and which degradation-related perturbations were suppressed. We designed two types of interventions, task interventions and degradation interventions, and calculated standardized representation distances between paired samples to obtain representation shifts at different stages (Fig.~\figref{fig:qtdd_sim_structure}{G}). We examined the responses to both types of intervention for degraded inputs, diffusion outputs, diffusion hidden representations, and restoration residuals, respectively. The results show that representation distances induced by task changes and degradation interventions were both compressed after moving from degraded inputs to diffusion outputs and hidden representations. However, the reduction in representation shifts induced by nuisance factors, such as noise, channel loss, and gain changes, was more pronounced, whereas task-related shifts induced by changes in behavioral conditions were relatively better preserved. These differential changes indicate that the diffusion restoration process reorganizes neural representations by reducing their sensitivity to degradation-related perturbations while relatively preserving information associated with movement conditions. Such behavior-related representations provide a potential source of motor-neural knowledge for subsequent teacher--student distillation. To further determine which variables are affected by this selective representation learning during diffusion restoration, we applied information probes to different frozen representations. The continuous variables included the true latent state, position, velocity, movement phase, endpoint proximity, and curvature, which were evaluated using regression probes. Discrete variables such as movement direction and degradation type were evaluated using normalized classification information scores. Taking the degraded input as the reference, we calculated the information gain $\Delta S$ and constructed a three-dimensional visualization of variable-specific information across clean inputs, degraded inputs, diffusion outputs, hidden representations, and restoration residuals (Fig.~\figref{fig:qtdd_sim_structure}{H}). The results show that movement-related and degradation-related information undergo different transformations across representation stages. Movement-phase information was retained in the diffusion output and hidden representations, with prominent enhancement of endpoint-related information in the hidden representations. Together with the paired representation shifts in Fig.~\figref{fig:qtdd_sim_structure}{G}, these results characterize the selective organization of motor-related information during diffusion restoration. This organization provides a representational basis for transferring movement-related neural knowledge to the downstream decoder through feature distillation, particularly for continuous trajectory dynamics and endpoint-related movement states.

\section{Discussion}
\label{sec:qtdd_discussion}

Using chronic intracortical recordings obtained during the rhesus macaque reaching task, we investigated the relationship between neural recording quality, movement-related neural structure and continuous trajectory decoding. Our findings suggest that statistically degraded neural activity can retain information associated with motor behaviour. Trajectory-conditioned diffusion reproduced major population activity patterns and direction-dependent neural responses, while the representation analyses revealed changes in the accessibility of movement information during neural restoration and feature distillation. These findings provide a perspective on the utilization of heterogeneous neural recordings for intracortical motor decoding.

From the perspective of behavioral decoding of intracortical neural signals, signal quality and task relevance are not the same concept. Gallego et al. showed that behavior-related low-dimensional neural dynamics in neural signals exhibit long-term stability \cite{ref14}. If neural signals undergo quality degradation such as signal drift, channel loss, or increased noise, but movement-direction structure or other behavior-related population structure remains, these signals can still have substantial value for restoration and decoding. This is the main reason for introducing $Q_s$ and $A_s$ into QTDD. In Fig.~\figref{fig:qtdd_quality_repair}{A}, neural recordings of medium and low quality are not simply arranged continuously along a single quality axis. Some recordings retain relatively high recoverability despite reduced quality. The results in Fig.~\figref{fig:qtdd_quality_repair}{B} further show how this quality-aware strategy relates to differences in the internal variability of real data. Directional consistency in low-quality recoverable data does not decrease markedly, indicating that effective behavior-related neural structure remains. In Fig.~\figref{fig:qtdd_decoding}{D}, the reduction in decoding performance after removing the quality-aware module shows that this strategy provides an effective mechanism for controlling information use. 

These results indicate that a central role of QTDD is to delimit the model's domain of reliable inputs. High-quality data provide stable sources for diffusion, whereas medium- and low-quality recoverable data can undergo more targeted neural restoration. When $A_s$ falls below the threshold, the model is restricted from further learning from these signals, to avoid generating spurious redundant movement information when genuine task structure is insufficient. Thus, the quality-aware strategy is not simply about retaining or discarding data. Instead, it considers how much reliable task information remains and how strongly that behavior-related neural information should be used. This is also consistent with the recent research direction of Tsam Kiu Pun et al., who used neural activity itself to identify decoder instability online \cite{ref18}. Therefore, quality assessment in long-term brain--computer interfaces should not be regarded only as a preprocessing stage; it can also be part of the model itself. A more practical BCI system may need not only to maintain neural statistics consistent with those at the beginning of training but also to continually determine whether the current neural samples can still support behavioral inference.


Diffusion models for neural data generation generally aim to approximate the real data distribution, and commonly used evaluation metrics include the firing-rate distribution and Jensen--Shannon divergence. If the outputs of a diffusion generative model lack neural activity associated with behavioral variables, downstream trajectory prediction may still deteriorate. Jaivardhan Kapoor et al. successfully used a diffusion model in a low-dimensional space to generate signals for previously unseen trajectories based on motor tasks, while retaining reasonable population statistics \cite{ref31}. This result suggests that diffusion models are suitable not only for general time series but also for learning complex behavior-conditioned neural population distributions. Our results in Fig.~\figref{fig:qtdd_decoding}{C} indicate that introducing movement trajectory conditions into a diffusion model can constrain generation by both neural statistics and behavioral structure, allowing it to learn neural dynamical relationships associated with behavioral variables. The comparison of population-count distributions (Fig.~\figref{fig:qtdd_quality_repair}{D}) revealed the population-count distributions of diffusion-generated and real data. The low Jensen--Shannon divergence indicates that the generated data did not substantially disrupt overall activity statistics. The correspondence in mean firing rates indicates that the generated data also retain the relative firing-rate structure of the recorded neural population. We found that the tuning peaks and troughs across the eight movement directions were largely preserved by QTDD (Fig.~\figref{fig:qtdd_quality_repair}{F}). Cortical-surface visualizations revealed correspondence between real and diffusion-restored population modulation patterns under different reaching conditions (Fig.~\ref{fig:qtdd_brain}). These observations extend the evaluation of neural restoration from unit-level tuning to movement-dependent population responses. 

Parsa Vahidi et al. also found that, compared with overall neural dynamics, intrinsic behaviorally relevant neural dynamics can provide higher behavioral prediction performance in motor tasks \cite{ref33}. Such behaviorally consistent neural structures can also be examined concretely in a controllable simulator by varying movement trajectory parameters. In the simulator, the generated responses retain the main neural response patterns even when trajectory conditions such as direction, path speed, endpoint state, and curvature are changed. The mapping between changes in movement conditions and neural responses is also reflected in fine-grained trajectory decoding near movement endpoints. In Fig.~\figref{fig:qtdd_sim_structure}{F}, endpoint-related neural coding was independently modulated without changing non-endpoint activity, suggesting that the neural state associated with endpoint trajectories corresponds to a local movement phase with a distinct neural information structure. The principal reason for QTDD's advantage in endpoint decoding is its ability to learn and restore neural mappings associated with endpoint movement states, which is also related to the work of Parsa Vahidi et al. \cite{ref35}. Therefore, evaluating neural signal generation models using only distributional differences and correlations may not capture their full value; preservation of motor-neural tuning and downstream task performance can also be considered. The improvement in endpoint decoding in this study is one example, and this perspective could be extended to local states with high control value, including movement onset, online correction, high-curvature turns, and grasp closure.


Stage I has restored neural structures consistent with behavior, and it is also important that the high-level representations formed during diffusion can be effectively retained for downstream decoding. In Stage II, QTDD transfers the high-level representations formed by the diffusion teacher to a downstream decoder through knowledge distillation, turning the diffusion generative model from a simple preprocessing module into a teacher of motor-neural representations. The probing results for the three representation heads in Fig.~\figref{fig:qtdd_quality_repair}{H} indicate that the Student does not distill the entirety of the motor-neural knowledge. Transferring prior knowledge from the diffusion model does not require an idealized, exact replication. This distillation requires the Student to extract from the Teacher the components most relevant to downstream behavioral regression, thereby improving two-dimensional continuous trajectory prediction. This interpretation shares a common principle with DPAD's prioritization of behaviorally relevant dynamics \cite{ref34}. 

This form of prior-knowledge transfer is further supported by the simulation experiments. In Fig.~\figref{fig:qtdd_sim_structure}{G}, after moving from the degraded input to the diffusion output and hidden representations, the representation shifts caused by both task changes and degradation perturbations were compressed. The transfer achieved by diffusion distillation takes the form of selective compression of motor-neural knowledge. The model becomes less sensitive to recording degradation factors while relatively preserving representation differences caused by changing movement conditions. This selectivity is not confined to distillation as a whole; it is also reflected in trajectory variables associated with neural activity across movement phases. This helps explain why simply adding a generative model is insufficient to obtain the same performance. What matters is not only the generated neural signals, but also the behavior-related prior representations organized through distillation and whether these representations can reach the final decoder. 

Similar task-oriented representation ideas also appear in other neural decoding studies. Han et al. used disentangled representation learning to explicitly separate factors relevant to downstream tasks \cite{ref57}. Lu et al. disentangled semantic and variation factors in EEG to preserve task-related information while suppressing unstable perturbations \cite{ref58}. These studies suggest that an effective signal generation and decoding framework should not merely transfer all information from the teacher network to the student indiscriminately; it can also establish a mechanism for selecting information according to downstream tasks. The larger decoding gains obtained near movement endpoints in this study illustrate the potential value of such task-oriented representation transfer. When endpoint-related information can be identified during diffusion, retained during distillation, and finally introduced into the trajectory regression space, the role of the generative model changes from simply improving input signals to shaping the motor-neural representations needed by the decoder.

\section{Methods}
\label{sec:qtdd_Method}
\begin{figure*}[!t]
    \centering
    \includegraphics[
        width=0.98\textwidth,
        height=0.75\textheight,keepaspectratio,
        trim=30bp 160bp 20bp 40bp,
        clip
    ]{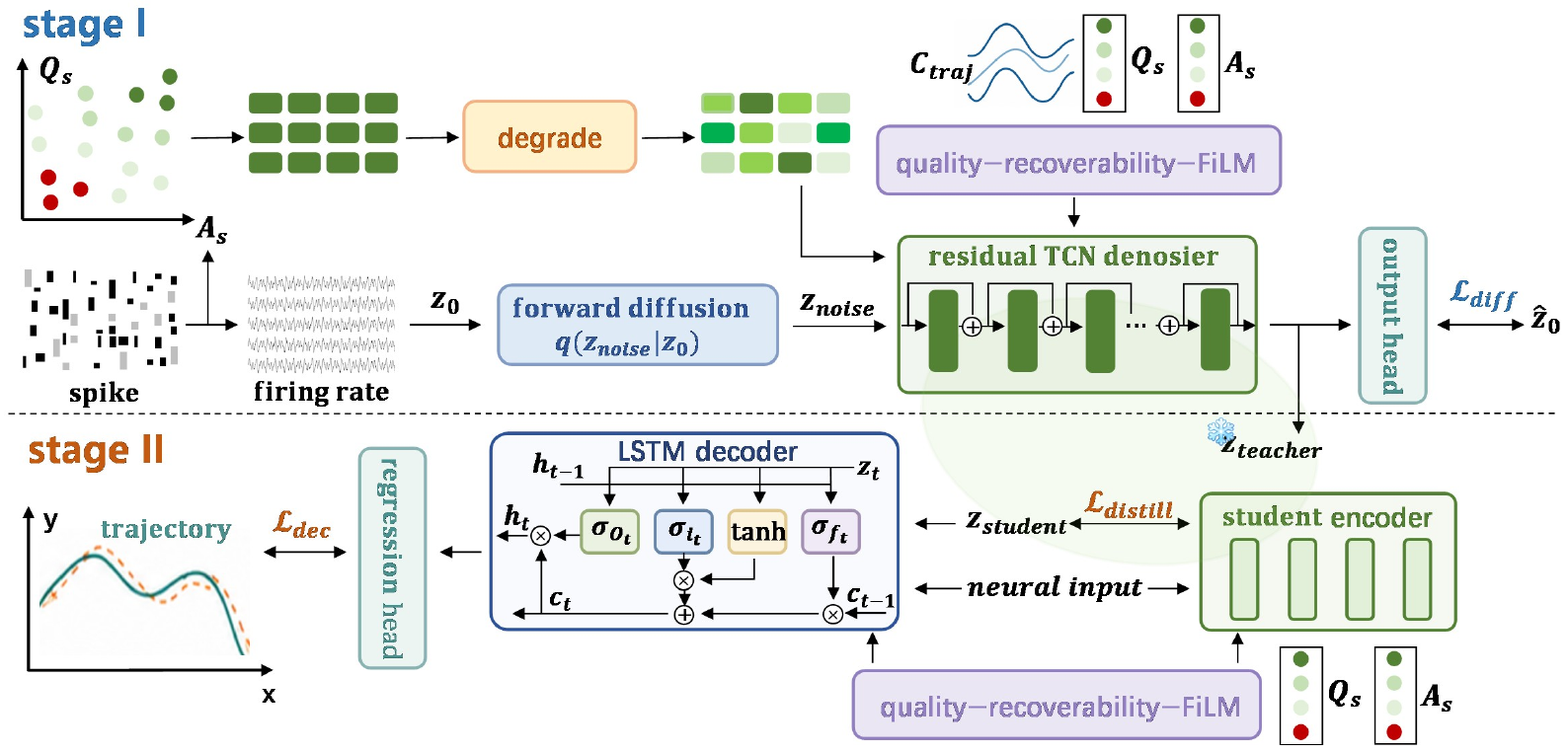}
    \caption{\textbf{Two-stage motor decoding framework based on
    quality-assessed trajectory-conditioned diffusion
    distillation.} In Stage I, the recording quality score
    $Q_s$, behavioral recoverability score $A_s$, and
    continuous trajectory conditions are used to train
    a quality-aware Residual TCN diffusion model.
    The model restores neural population structures
    consistent with the movement state from artificially
    degraded neural activity and learns high-level
    behavior-related teacher representations
    $z_{\mathrm{teacher}}$.
    The Stage I training loss is the diffusion loss
    $\mathcal{L}_{\mathrm{diff}}$.
    In Stage II, the diffusion teacher is frozen,
    and the neural priors are transferred to a student
    encoder through temporally aligned feature
    distillation. Together with a quality-modulated
    LSTM decoder, the model performs continuous
    two-dimensional trajectory regression.
    The Stage II training losses consist of the
    distillation loss $\mathcal{L}_{\mathrm{distill}}$
    and the decoding loss $\mathcal{L}_{\mathrm{dec}}$.}
    \label{fig:framework}
\end{figure*}

The proposed QTDD model learns movement trajectory features from monkey spike signals using a two-stage training strategy, as illustrated in (Fig.~\ref{fig:framework}). In Stage I, the model takes degraded neural activity, 24-dimensional movement trajectory conditions, and high-quality neural activity as inputs, and learns neural structures associated with motor behavior through the forward diffusion and reverse denoising processes. In Stage II, motor-related neural representations from the diffusion denoising model are transferred to a downstream LSTM decoder through knowledge distillation, enabling continuous movement trajectory decoding. The two-stage optimization strategy allows QTDD to fully utilize the movement trajectory prior knowledge learned by the diffusion model to fit kinematic targets.The detailed network architecture of both stages, including the layer configurations, convolutional kernel sizes and output dimensions, is provided in Extended Data Table~\ref{tab:qtdd_architecture}.


\subsection{Assessment of recording quality and behavioural recoverability}

Intracortical neural recordings acquired at different times are often affected by neuronal loss, signal drift, and noise, resulting in uneven data quality that limits model learning. Directly removing low-quality data reduces the number of samples, whereas retaining all data indiscriminately introduces abnormal neural activity. We define a quality score $Q_s$ and a recoverability score $A_s$ to quantify the overall reliability of neural recordings and the amount of recoverable motor-related structure remaining in the recordings, respectively. The scores $Q_s$ and $A_s$ were estimated using a small subset of trials selected exclusively from the training set. Neural signal quality is assessed from three aspects: firing-rate stability, neural response consistency, and task relevance. For neural unit $n$, firing-rate stability is defined as

\begin{equation}
\label{eq:quality_fr}
S_s^{\mathrm{FR}}
=\frac{1}{N_s}\sum_{n=1}^{N_s}S_{s,n}^{\mathrm{FR}}
=\frac{1}{N_s}\sum_{n=1}^{N_s}
\left[
1-\frac{
|\bar r_{s,n}^{(1)}-\bar r_{s,n}^{(2)}|
}{
\bar r_{s,n}^{(1)}+\bar r_{s,n}^{(2)}+\epsilon
}
\right]
\end{equation}

where $\bar r_{s,n}^{(1)}$ and $\bar r_{s,n}^{(2)}$ denote the mean firing rates in the earlier and later periods, and $\epsilon$ is a constant. Factors such as temporal drift reduce this score. To assess the consistency of neural responses within a movement direction, we alternately assign trials from the same task direction to two subsets. A mean peri-stimulus time histogram (PSTH) is computed for each subset, yielding the neural response consistency:

\begin{equation}\label{eq:quality_psth}
S_s^{\mathrm{PSTH}}
=\frac{1}{|\mathcal D_s^{\mathrm{valid}}|}
\sum_{d\in\mathcal D_s^{\mathrm{valid}}}\rho_{s,d}^{\mathrm{PSTH}}
\end{equation}

\begin{equation}\label{eq:quality_psth_rho}
\rho_{s,d}^{\mathrm{PSTH}}
=\frac{\bigl(\mathbf p_{s,d}^{(A)}-\bar{\mathbf p}_{s,d}^{(A)}\bigr)^\top
\bigl(\mathbf p_{s,d}^{(B)}-\bar{\mathbf p}_{s,d}^{(B)}\bigr)}
{\bigl\|\mathbf p_{s,d}^{(A)}-\bar{\mathbf p}_{s,d}^{(A)}\bigr\|_2
\bigl\|\mathbf p_{s,d}^{(B)}-\bar{\mathbf p}_{s,d}^{(B)}\bigr\|_2+\epsilon}
\end{equation}

Here, $\mathcal D_s^{\mathrm{valid}}$ denotes the set of valid movement directions satisfying the minimum trial-count requirement, and $\mathbf p_{s,d}^{(A)}=\operatorname{vec}(\mathrm{PSTH}_{s,d}^{(A)})$, $\mathbf p_{s,d}^{(B)}=\operatorname{vec}(\mathrm{PSTH}_{s,d}^{(B)})$. Task relevance considers both neural-unit direction-tuning strength and the predictability of kinematic variables by a lightweight baseline decoder. It is defined as

\begin{subequations}\label{eq:quality_task}
\begin{align}
S_s^{\mathrm{task}}
&=\frac{1}{2}\bigl(S_s^{\mathrm{tuning}}+S_s^{\mathrm{dec}}\bigr)\label{eq:quality_task_average}\\
S_s^{\mathrm{tuning}}
&=\operatorname{clip}_{[0,1]}\!\left(
\frac{\frac{1}{N_s}\sum_{n=1}^{N_s}m_{s,n}^{\mathrm{dir}}-P_5(\widetilde S^{\mathrm{tuning}})}
{P_{95}(\widetilde S^{\mathrm{tuning}})-P_5(\widetilde S^{\mathrm{tuning}})+\epsilon}
\right)\label{eq:quality_task_tuning}\\
S_s^{\mathrm{dec}}
&=\operatorname{clip}_{[0,1]}\!\left(
\frac{R_s^2-P_5(R^2)}
{P_{95}(R^2)-P_5(R^2)+\epsilon}
\right)\label{eq:quality_task_dec}
\end{align}
\end{subequations}

Here, $S_s^{\mathrm{tuning}}$ denotes the tuning strength, while $S_s^{\mathrm{dec}}$ denotes the $R^2$ of a linear decoder from neural firing rates to movement velocity. Both undergo normalization. The final quality score is defined as

\begin{equation}\label{eq:quality_score}
Q_s=\frac{1}{3}\left(S_s^{\mathrm{FR}}+S_s^{\mathrm{PSTH}}+S_s^{\mathrm{task}}\right)
\end{equation}

Because low-quality neural data may still contain recoverable motor-related neural activity, the recoverability score is defined as

\begin{equation}\label{eq:recoverability_score}
A_s=\frac{1}{3}\left(S_s^{\mathrm{PSTH}}+S_s^{\mathrm{tuning}}+S_s^{\mathrm{dec}}\right)
\end{equation}

Compared with $Q_s$, $A_s$ places greater emphasis on whether degraded recordings retain stable trial structure, direction tuning, and decodable motor information. We use percentile thresholds based on the empirical distributions of $Q_s$ and $A_s$ for adaptive stratification:

\begin{equation}\label{eq:quality_classes}
C_s=\begin{cases}
\text{non-recoverable}, & A_s<\tau_A\\
\text{high-quality}, & A_s\geq\tau_A,\ Q_s\geq\tau_Q^{\mathrm{high}}\\
\text{low recoverable}, & A_s\geq\tau_A,\ Q_s\leq\tau_Q^{\mathrm{low}}\\
\text{medium recoverable}, &
\begin{gathered}
A_s\geq\tau_A,\\
\tau_Q^{\mathrm{low}}<Q_s<\tau_Q^{\mathrm{high}}
\end{gathered}
\end{cases}
\end{equation}

Sessions satisfying $A_s\geq\tau_A$ and $Q_s\geq\tau_Q^{\mathrm{high}}$ are defined as high-quality data and used to construct the clean reference for the Stage I diffusion model. When $A_s<\tau_A$, insufficient task-related structure remains in the neural activity; these sessions are classified as non-recoverable and excluded.

\subsection{Simulation of neural recording degradation}

To enable the diffusion model to learn to restore degraded neural recordings to reliable neural states rather than adapt to a fixed noise pattern, we use the firing-rate representation of high-quality intracortical data as the clean reference and construct synthetic degradations covering amplitude, channel, temporal, and local structural variations.

For the clean firing rate $R_{n,t}^{\mathrm{clean}}$ of neural unit $n$ at time $t$, degradation consists of global firing-rate attenuation, neural-unit dropout, channel scaling, temporal jitter, local temporal masking, slow drift, and additive observation noise. The global firing-rate thinning coefficient is sampled as

\begin{equation}\label{eq:degradation_eta}
\eta\sim\mathcal U(0.55,0.95)
\end{equation}

Neural-unit dropout is applied with probability $0.08$, and the random scaling factor for the remaining activity is drawn from $\mathcal U(0,0.15)$. To simulate cross-channel gain variations and short temporal misalignment, we further set

\begin{equation}\label{eq:degradation_gain_shift}
\begin{aligned}
a_n&\sim\operatorname{LogNormal}(0,0.25^2)\\
\Delta_n&\sim\mathcal U\{-2,-1,0,1,2\}
\end{aligned}
\end{equation}

Here, $\Delta_n$ denotes a temporal offset measured in 20-ms bins. Local distortions are introduced by random temporal masks with a mask probability of $0.20$ and a maximum segment length of $0.18T$. For slow drift commonly observed in chronic recordings, we define

\begin{equation}\label{eq:degradation_drift}
\begin{aligned}
d_{n,t}&=\exp(\rho_n\ell_t)\\
\rho_n&\sim\mathcal N(0,0.15^2)\\
\ell_t&\in[-0.5,0.5]
\end{aligned}
\end{equation}

We also add observation noise scaled to the original firing-rate magnitude:

\begin{equation}\label{eq:degradation_noise}
\begin{aligned}
\epsilon_{n,t}&\sim\mathcal N(0,\sigma_\epsilon^2)\\
\sigma_\epsilon&=0.08\operatorname{Std}(R^{\mathrm{clean}})
\end{aligned}
\end{equation}

These degradations simulate overall firing-rate attenuation, neural-unit dropout, channel failure, gain drift, temporal misalignment, transient distortion, slow drift, and background noise in chronic intracortical recordings. To compress the long-tailed firing-rate distribution and obtain a continuous representation suitable for Gaussian diffusion, we apply the same logarithmic data transformation to the clean and degraded rates. We then perform standard forward diffusion and jointly constrain the reverse denoising process with movement trajectory states and recording quality.

\subsection{Movement trajectory conditioning}

During diffusion model training, for a randomly sampled diffusion step $t$, the forward diffusion process is defined as

\begin{equation}
\label{eq:qtdd_forward_diffusion}
z_{\mathrm{noise}}
=\sqrt{\bar\alpha_t}\,z_0
 +\sqrt{1-\bar\alpha_t}\,\epsilon,
\quad \epsilon\sim\mathcal N(\mathbf 0,I)
\end{equation}

Here, $\bar\alpha_t=\prod_{k=1}^{t}\alpha_k$ is determined by a predefined noise schedule.

Unlike standard diffusion, the objective of this study is not only to restore firing-rate sequences with realistic neural statistics, but also to learn the correspondence between neural activity and continuous motor behavior. Therefore, the movement variables temporally aligned with neural activity are encoded as trajectory conditions:

\begin{equation}
\label{eq:qtdd_traj_condition}
\begin{aligned}
c_t^{\mathrm{traj}}=\bigl[&e_t,\phi_t,\mathbf p_t,\mathbf v_t,\mathbf a_t,
\mathbf g_t,s_t,\kappa_t,\delta_t,\tilde e_t,\\
&\|\mathbf a_t\|_2,\mathbf u_t,\mathbf u_t^g,\mathbf d_t,
\Delta s_t,\|\mathbf p_t\|_2,\mathbb I(\Delta s_t<0)\bigr]
\end{aligned}
\end{equation}

To describe the absolute trajectory state, local dynamics, and movement state relative to the target, we construct a 24-dimensional, time-aligned behavioral representation from continuous two-dimensional cursor trajectories. Position and velocity are first normalized in scale, and the acceleration-related feature is computed from the first-order temporal difference of normalized velocity:

\begin{equation}
\label{eq:qtdd_normalized_kinematics}
\begin{aligned}
\mathbf p_t&=[x_t,y_t]/40\\
\mathbf v_t&=[v_{x,t},v_{y,t}]/100\\
\mathbf a_t&=(\mathbf v_t-\mathbf v_{t-1})
\end{aligned}
\end{equation}

With the endpoint position $\mathbf p_T$ as a reference, we further define the target vector, speed, and endpoint distance:

\begin{equation}
\label{eq:qtdd_goal_speed_distance}
\begin{aligned}
\mathbf g_t&=(\mathbf p_T-\mathbf p_t)\\
s_t&=\|\mathbf v_t\|_2\\
\delta_t&=\|\mathbf g_t\|_2
\end{aligned}
\end{equation}

The soft proximity to the true target is then constructed as

\begin{equation}
\label{eq:qtdd_soft_endpoint}
\tilde e_t=\exp\!\left[-\left(\frac{\delta_t}{0.20}\right)^2\right]
\end{equation}

Movement heading and target direction are written as

\begin{equation}
\label{eq:qtdd_heading_target}
\begin{aligned}
\mathbf u_t&=\frac{\mathbf v_t}{\|\mathbf v_t\|_2+\epsilon}\\
\mathbf u_t^g&=\frac{\mathbf p_T-\mathbf p_t}{\|\mathbf p_T-\mathbf p_t\|_2+\epsilon}
\end{aligned}
\end{equation}

The eight-direction task labels are encoded in sine and cosine form:

\begin{equation}
\label{eq:qtdd_direction_code}
\mathbf d_t=
\bigl[\sin\!\bigl(\frac{2\pi m_t}{8}\bigr),
\cos\!\bigl(\frac{2\pi m_t}{8}\bigr)\bigr],
\,m_t\in\{0,1,\ldots,7\}
\end{equation}

To describe local geometric changes in the trajectory, we define

\begin{equation}
\label{eq:qtdd_curvature_speed_change}
\begin{aligned}
\kappa_t&=\tanh\!\left(\frac{|\mathbf v_t\times\mathbf a_t|}{\|\mathbf v_t\|_2^3+\epsilon}\right)\\
\Delta s_t&=s_t-s_{t-1}
\end{aligned}
\end{equation}

We further include acceleration magnitude, position norm, deceleration flag, movement phase, and endpoint mask. The resulting $c_t^{\mathrm{traj}}$ covers position, movement direction, local speed changes, trajectory curvature, movement phase, and target proximity. The dimensions and descriptions of all trajectory condition variables are listed in Extended Data Table~\ref{tab:qtdd_traj_condition}.


\subsection{Trajectory-Conditioned Diffusion Model}

\label{subsec:trajectory_diffusion}

At the $t$-th diffusion step, we map the current input, diffusion timestep embedding, and trajectory condition into a shared hidden space, using a $1\times1$ convolution for channel projection into the hidden space of the TCN diffusion denoising network. The diffusion denoising network uses seven Residual TCN blocks as its backbone to model noisy neural sequences at multiple temporal scales. We concatenate the diffusion state $z_{\mathrm{noise}}$, the log-transformed degraded firing-rate representation $z_{\mathrm{deg}}$, and the temporally aligned trajectory condition $c_t^{\mathrm{traj}}$ along the feature dimension. The concatenated features are projected into a shared hidden space through a $1\times1$ convolution, obtaining the initial hidden representation $h_0$. The hidden representation then passes sequentially through seven residual temporal convolutional blocks. Each TCN block uses one-dimensional dilated convolution as its main temporal operator to enlarge the effective receptive field while preserving the sequence length. This enables the network to capture both local firing-rate fluctuations and motor-related neural dynamics over longer temporal ranges. Residual connections alleviate gradient attenuation in the deep diffusion denoising network.

Because neural recordings differ substantially, movement trajectory conditions alone are insufficient for the denoising network to adapt to neural inputs of different quality. To enable the diffusion denoising network to adapt to changes in both movement state and recording quality, we introduce the diffusion timestep, quality score $Q_s$, and recoverability score $A_s$ into every Residual TCN block for quality-aware modulation of hidden features. For the $l$-th block, channel-wise scaling and bias parameters are generated from the sinusoidal embedding of the diffusion timestep and the two scores:

\begin{equation}
\label{eq:qtdd_film_params}
[\gamma_l,\beta_l]
=W_l\operatorname{MLP}\bigl([\operatorname{Emb}(t);Q_s;A_s]\bigr)+b_l
\end{equation}

Quality-conditioned modulation is then performed after GroupNorm:

\begin{equation}
\label{eq:qtdd_film_modulate}
\tilde h_l=(1+\gamma_l)\odot\operatorname{GN}(h_l)+\beta_l
\end{equation}

The modulated features undergo SiLU nonlinear activation and the $l$-th one-dimensional dilated convolution to extract temporal information. The result is added to the original hidden state through an identity residual path:

\begin{equation}
\label{eq:qtdd_tcn_residual}
\begin{aligned}
u_l&=\operatorname{Conv1D}^{(d_l)}\bigl[\operatorname{SiLU}(\tilde h_l)\bigr]\\
h_{l+1}&=h_l+u_l,\qquad l=0,1,\ldots,6
\end{aligned}
\end{equation}

Here, $d_l$ denotes the dilation factor of the $l$-th TCN block. In this structure, movement trajectory conditions determine the behavior-related structures to be restored during denoising, while $Q_s$ and $A_s$ modulate the response strength of features at each layer under different recording quality conditions. Through multiple dilated convolutional layers and residual updates, the network progressively maps degraded and noisy neural representations back to a firing-rate space consistent with the movement state.

After seven Residual TCN blocks, the hidden representation of the final block is defined as the diffusion teacher feature $z_{\mathrm{teacher}}$. It is frozen after Stage I training and used for feature distillation in Stage II. The teacher feature $z_{\mathrm{teacher}}$ is passed to an output head consisting of GroupNorm, SiLU, a $1\times1$ convolution, and Softplus to predict the denoised firing-rate representation:

\begin{equation}
\label{eq:qtdd_output_head}
\hat z_0=\operatorname{Softplus}\Bigl[
\operatorname{Conv}_{1\times1}\bigl(
\operatorname{SiLU}(\operatorname{GN}(z_{\mathrm{teacher}}))
\bigr)\Bigr]
\end{equation}

The main objective of Stage I is to make the diffusion model predictions close to high-quality neural activity, so that the diffusion model learns neural--motor relationships. For the diffusion prediction $\hat z_0$, the Stage I model loss is defined as

\begin{align}
\mathcal{L}_{\mathrm{diff}}
&= \mathcal{L}_{\mathrm{rate}}
+ \lambda_c \mathcal{L}_{\mathrm{count}}
+ \lambda_d \mathcal{L}_{\mathrm{dyn}}
+ \lambda_p \mathcal{L}_{\mathrm{pat}}
+ \lambda_{\mathrm{pop}} \mathcal{L}_{\mathrm{pop}}
\notag\\
&= \frac{1}{NT}\sum_{n,t}w_t\,
\mathrm{SmoothL1}(\hat{z}_0,z_0)
\notag\\
&\quad + \lambda_c\,\mathrm{PoissonNLL}\!\left(
\Delta t[\exp(\hat{z}_0)-1],x^{\mathrm{clean}}
\right)
\notag\\
&\quad + \lambda_d\,\mathrm{SmoothL1}
(\Delta_t\hat{z}_0,\Delta_t z_0)
\label{eq:qtdd_diffusion_loss}\\
&\quad + \lambda_p
\left[1-\cos(\hat{z}_{0,:,t},z_{0,:,t})\right]
\notag\\
&\quad + \lambda_{\mathrm{pop}}\,
\mathrm{SmoothL1}\!\left(
\frac{1}{N}\sum_n\hat{z}_0,
\frac{1}{N}\sum_n z_0
\right)
\notag
\end{align}

where $w_t=1+\lambda_{\mathrm{end}}\tilde e_t$. Here, $\mathcal L_{\mathrm{rate}}$ is the basic clean-rate reconstruction objective, $\mathcal L_{\mathrm{count}}$ constrains the consistency between the restored rate and the original spikes, $\mathcal L_{\mathrm{dyn}}$ enforces local dynamical consistency, $\mathcal L_{\mathrm{pat}}$ represents instantaneous neural population pattern similarity and $\mathcal L_{\mathrm{pop}}$ preserves the statistical structure of neural population activity.

\subsection{Diffusion representation distillation}
\label{subsec:qtdd_distilled_decoder}

The Stage I diffusion denoising network learns hidden features of neural population dynamics and their relationships with motor behavior during progressive noise removal. To make full use of the high-level neural prior knowledge learned by the diffusion model and improve the downstream decoder's ability to decode movement trajectories, we fix the Stage I diffusion denoiser as the teacher model and transfer its internal motor-related neural knowledge to a low-dimensional student encoder through representation distillation. The student model aims to approximate the high-level neural representations formed during diffusion denoising. For neural time point $t$, the teacher hidden representation is denoted by $z_{\mathrm{teacher},t}$. Because teacher and student features have different representation spaces, we use the projection mappings $P_T(\cdot)$ and $P_S(\cdot)$ to project them into a shared 32-dimensional feature space for distillation:

\begin{equation}
\label{eq:qtdd_teacher_projection}
h_t^T=\operatorname{sg}\!\left[P_T\!\left(z_{\mathrm{teacher},t}\right)\right]
\end{equation}

\begin{equation}
\label{eq:qtdd_student_encoder}
z_{\mathrm{student},1:T}
=E_S\!\left(r_{1:T}^{\mathrm{obs}},Q_s,A_s\right)
\end{equation}

\begin{equation}
\label{eq:qtdd_student_projection}
h_t^S=P_S\!\left(z_{\mathrm{student},t}\right)
\end{equation}

Here, $E_S(\cdot)$ denotes the student encoder, $r_{1:T}^{\mathrm{obs}}$ is the currently observed neural sequence. $Q_s$ and $A_s$ denote session-level recording quality and recoverability, respectively. $\operatorname{sg}(\cdot)$ denotes stop-gradient. The teacher parameters remain frozen throughout Stage II training. Continuous trajectory decoding requires the model to maintain the temporal correspondence between neural activity and instantaneous movement states. Therefore, we perform teacher--student representation alignment at each 20-ms time step. The feature distillation objective is defined as

\begin{equation}
\label{eq:qtdd_distillation_loss}
\mathcal L_{\mathrm{distill}}
=\frac{1}{T}\sum_{t=1}^{T}w_t
\left\|h_t^S-h_t^T\right\|_2^2
\end{equation}

where $w_t=1+\lambda_{\mathrm{end}}\tilde e_t$. $\tilde e_t$ is the soft endpoint proximity, and $\lambda_{\mathrm{end}}$ controls the additional weight for the endpoint-near region. This allows the distillation constraint to remain effective throughout the movement while increasing the strength of knowledge transfer near the target. We also introduce quality modulation during downstream decoder training. The student encoder representation is thus given by

\begin{equation}
\label{eq:qtdd_student_gate}
g_s^{\mathrm{feat}}=\sigma\!\left(W_g[Q_s;A_s]+b_g\right)
\end{equation}

\begin{equation}
\label{eq:qtdd_student_modulation}
\tilde z_{\mathrm{student},t}
=g_s^{\mathrm{feat}}\odot z_{\mathrm{student},t}
\end{equation}

Here, $g_s^{\mathrm{feat}}$ has the same dimensionality as the student feature, allowing different feature dimensions to be selectively enhanced or suppressed according to recording reliability and behavioral recoverability. 

\subsection{Continuous movement trajectory decoder}

The quality-gated student representation is further combined with short-term changes and long-term dependencies in the current neural activity. We use an LSTM to recursively model continuous neural states. For the $t$-th time point, we first map the current neural sample, the quality-gated student representation, and task-state information available at inference to a shared decoder space:

\begin{equation}
\label{eq:qtdd_decoder_input}
u_t=\mathcal{F}_{\mathrm{dec}}\!\left(
r_t^{\mathrm{obs}},
\tilde z_{\mathrm{student},t},
Q_s,A_s
\right)
\end{equation}

Temporal recurrence is then performed:

\begin{equation}
\label{eq:qtdd_lstm}
(h_t^{\mathrm{dec}},c_t^{\mathrm{dec}})
=\operatorname{LSTM}\!\left(
u_t,h_{t-1}^{\mathrm{dec}},c_{t-1}^{\mathrm{dec}}
\right)
\end{equation}

Here, $h_t^{\mathrm{dec}}$ denotes the decoder hidden state, and $c_t^{\mathrm{dec}}$ denotes the memory state. The LSTM combines the high-level neural priors obtained through distillation with neural evidence at the current time point, establishing a dynamic mapping from neural population activity to continuous movement states.

Because neural recording conditions differ across sessions and can affect the decoder hidden representation, we further introduce quality-conditioned FiLM at the LSTM output:

\begin{equation}
\label{eq:qtdd_decoder_film_params}
[\gamma_s^{\mathrm{dec}},\beta_s^{\mathrm{dec}}]
=\operatorname{MLP}_{\mathrm{FiLM}}([Q_s;A_s])
\end{equation}

\begin{equation}
\label{eq:qtdd_decoder_film}
\tilde h_t^{\mathrm{dec}}
=(1+\gamma_s^{\mathrm{dec}})\odot h_t^{\mathrm{dec}}+\beta_s^{\mathrm{dec}}
\end{equation}

Finally, we use a position regression head:
\begin{equation}
\label{eq:qtdd_position_head}
\hat y_t=H_{\mathrm{pos}}\!\left(\tilde h_t^{\mathrm{dec}}\right)
\end{equation}

Here, $\hat y_t\in\mathbb R^2$ is the predicted two-dimensional position. Stage II jointly constrains trajectory position, diffusion representation transfer, local movement dynamics, and temporal trajectory smoothness. The position regression loss is defined as

\begin{equation}
\label{eq:qtdd_trajectory_loss}
\mathcal L_{\mathrm{traj}}
=\frac{1}{T}\sum_{t=1}^{T}w_t
\left\|\hat y_t-y_t\right\|_2^2
\end{equation}

The auxiliary velocity loss is defined as

\begin{equation}
\label{eq:qtdd_velocity_loss}
\resizebox{0.86\columnwidth}{!}{$\displaystyle
\mathcal L_{\mathrm{vel}}
=\frac{1}{2(T-1)}
\sum_{t=2}^{T}
\left\|
(\hat y_t-\hat y_{t-1})-(y_t-y_{t-1})
\right\|_2^2
$}
\end{equation}

This explicitly constrains local movement changes in the hidden states. We impose a smoothness constraint on the second-order temporal differences of the predicted trajectory:

\begin{equation}
\label{eq:qtdd_smoothness_loss}
\resizebox{0.86\columnwidth}{!}{$\displaystyle
\mathcal L_{\mathrm{smooth}}
=\frac{1}{2(T-2)}
\sum_{t=2}^{T-1}
\left\|
\hat y_{t+1}-2\hat y_t+\hat y_{t-1}
\right\|_2^2
$}
\end{equation}

This suppresses high-frequency trajectory fluctuations that are inconsistent with the real continuous movement process. These three losses jointly form the decoding loss $\mathcal L_{\mathrm{dec}}$. The final Stage II optimization objective is


\begin{align}
\mathcal L_{\mathrm{stageII}}
&=\lambda_{\mathrm{dist}}\mathcal L_{\mathrm{distill}}
+\mathcal L_{\mathrm{dec}}
\notag\\
&=\lambda_{\mathrm{dist}}\mathcal L_{\mathrm{distill}}
+\mathcal L_{\mathrm{traj}}
+\lambda_v\mathcal L_{\mathrm{vel}}
+\lambda_s\mathcal L_{\mathrm{smooth}}
\notag\\
&=\frac{1}{T}\sum_{t=1}^{T}w_t
\bigl[
\lambda_{\mathrm{dist}}\|h_t^S-h_t^T\|_2^2
+\|\hat y_t-y_t\|_2^2
\bigr]
\label{eq:qtdd_stageii_total}\\
&\quad+\frac{\lambda_v}{2(T-1)}
\sum_{t=2}^{T}
\bigl\|(\hat y_t-\hat y_{t-1})-(y_t-y_{t-1})\bigr\|_2^2
\notag\\
&\quad+\frac{\lambda_s}{2(T-2)}
\sum_{t=2}^{T-1}
\|\hat y_{t+1}-2\hat y_t+\hat y_{t-1}\|_2^2
\notag
\end{align}

Here, $w_t=1+\lambda_{\mathrm{end}}\tilde e_t$, $\lambda_{\mathrm{dist}}$, $\lambda_v$, and $\lambda_s$ control diffusion representation transfer, local velocity supervision, and trajectory smoothness, respectively. $\mathcal L_{\mathrm{traj}}$ constrains the final two-dimensional position accuracy, $\mathcal L_{\mathrm{distill}}$ transfers the behavior-related neural prior knowledge formed in Stage I to the student, $\mathcal L_{\mathrm{vel}}$ preserves local movement dynamics and $\mathcal L_{\mathrm{smooth}}$ maintains the temporal consistency of continuous trajectories.

The training and validation loss profiles of the two-stage framework are shown in Extended Data Fig.~\ref{fig:qtdd_extended_convergence}. Both stages exhibited a progressive reduction in validation loss, followed by a relatively stable optimization phase. During model inference, the teacher hidden representation is no longer computed, and iterative reverse diffusion is not performed. The student encoder directly produces distilled representations from the neural sequence and prior knowledge, after which the LSTM completes continuous two-dimensional trajectory prediction.

\subsection{Intracortical electrodes and neural data acquisition}

The intracortical recordings analysed in this study were
obtained using ultraflexible microelectrode arrays
fabricated by standard microfabrication techniques.
The arrays comprised two gold (Au) conductive layers
embedded between three polyimide (PI) layers, each
1~$\mu$m thick, yielding an overall device thickness
of approximately 3~$\mu$m.
Each array contained eight spiral-shaped shanks with
a width of 20~$\mu$m, designed to facilitate electrode
implantation. Recording sites were distributed along
each shank over a length of 1,500~$\mu$m, with an
intersite spacing of 90~$\mu$m.
An implantation hole at the distal end of each shank
enabled mechanical coupling with a tungsten needle.
The tungsten needles were prepared by controlled
electrochemical etching, with a base diameter of
100~$\mu$m and a tip diameter of approximately
30~$\mu$m.
Following release from the fabrication substrate,
the flexible arrays were stored under sterile
conditions until implantation.

During the behavioural experiments, intracortical
neural activity was acquired using the TRODES
electrophysiological recording system (SpikeGadgets).
The recorded electrophysiological signals were
digitised and subjected to bandpass filtering before
spike detection. Multi-unit activity was extracted
independently from each recording channel using a
threshold-crossing approach, with a detection
threshold of 22~$\mu$V determined according to the
signal-to-noise characteristics of the recorded
waveforms. The present study used channel-level multi-unit threshold crossings
to characterise neural population activity.
These recordings provided the neural input for
subsequent firing-rate estimation, neural restoration
and continuous movement trajectory decoding.

\section{Data availability}
The intracortical neural recordings used in this study
are not currently publicly available owing to
data-sharing restrictions. All data-processing code
and methodological implementations are publicly
available at \url{https://github.com/pykier/qtdd/tree/main/dataprocessing}. 

\section{Animal subjects and ethical approval}
All animal procedures were approved by the Animal Management Committee of Lingang Laboratory (NZXSP-2022-1) and conducted in accordance with all relevant ethical regulations.

\section{Code availability}

All source code and documentation for QTDD are publicly
available as a Python package (Python version $\geq$ 3.11)
under the open-source GitHub at
\url{https://github.com/pykier/qtdd}.
The implementation of the two-stage training framework,
including trajectory-conditioned diffusion and feature
distillation, is available at \url{https://github.com/pykier/qtdd/tree/main/framework}.
The scripts for experimental and statistical analyses
are available at \url{https://github.com/pykier/qtdd/tree/main/experiment}.
The implementation of the trajectory-conditioned neural
simulation system is available at \url{https://github.com/pykier/qtdd/tree/main/simulation}.

\section{Acknowledgements}

We would like to thank all researchers and technical staff
involved in the rhesus macaque experiments, animal care,
and neural and behavioral data acquisition. We are
particularly grateful to Lingang Laboratory for its
support in animal experiments, neural recordings, and
data provision. We also appreciate the collaborative
efforts of all authors in experimental design, data
analysis, methodological development, and manuscript
preparation.We thank the open-source research community for making
software tools, algorithm implementations, and
computational resources publicly available. We are
grateful to members of the Key Laboratory of Smart
Manufacturing in Energy Chemical Process, Ministry of
Education, East China University of Science and
Technology, China; Lingang Laboratory, China;
the RIKEN Center for Advanced Intelligence Project,
Japan; and the Swartz Center for Computational
Neuroscience, University of California San Diego, USA,
for their constructive discussions and valuable
suggestions.Part of the computational work in this study was
carried out on the NVIDIA H200 GPU computing cluster
at the Key Laboratory of Smart Manufacturing in
Energy Chemical Process, Ministry of Education,
East China University of Science and Technology.
We gratefully acknowledge the computational resources
and technical support provided by the laboratory.This work was supported by the National Natural Science Foundation of China under Grant  62625603, U26C2003 and Brain Science and Brain-like Intelligence Technology National Science and Technology Major Project 2026ZD0221104, 2022ZD0208900. This work was also supported by the key core technologies under Grant BE2022064-1 and in part by the Lingang Laboratory under Grant No.LGL8998.

\section{Author contributions}

Jia Li conceived and developed the methodology. Jia Li and Zhouyu Ji performed the computational experiments and data analysis. Bin Min, Kai Liu, Zhengze Wang and Tianmeng He contributed to data collection. Junxian Li was responsible for data storage and management. Jing Jin and Shurui Li acquired funding to support the research. Jing Jin, Bin Min, Chengyu Li, Ke Qin, Tzyy-Ping Jung and Andrzej Cichocki supervised and guided the research. Jia Li drafted the manuscript. All authors reviewed and revised the manuscript and approved the final version.

\section{Competing interests}
There are no conflicts of interest among any of the authors.


\clearpage
\onecolumn
\captionsetup[figure]{format=plain}
\captionsetup[table]{
    format=plain,
    position=below,
    font={nbe,rm},
    labelfont=bf,
    textfont=md,
    justification=justified,
    singlelinecheck=false,
    skip=6bp
}
\setcounter{figure}{0}
\renewcommand{\thefigure}{\arabic{figure}}
\renewcommand{\figurename}{Extended Data Fig.}
\renewcommand{\theHfigure}{extended.\arabic{figure}}
\setcounter{table}{0}
\renewcommand{\thetable}{\arabic{table}}
\renewcommand{\tablename}{Extended Data Table}
\renewcommand{\theHtable}{extended.\arabic{table}}

\begin{figure}[!t]
    \centering
    \includegraphics[
    width=0.98\textwidth,
        height=0.75\textheight,keepaspectratio,
    trim=30bp 80bp 35bp 30bp,
    clip
    ]{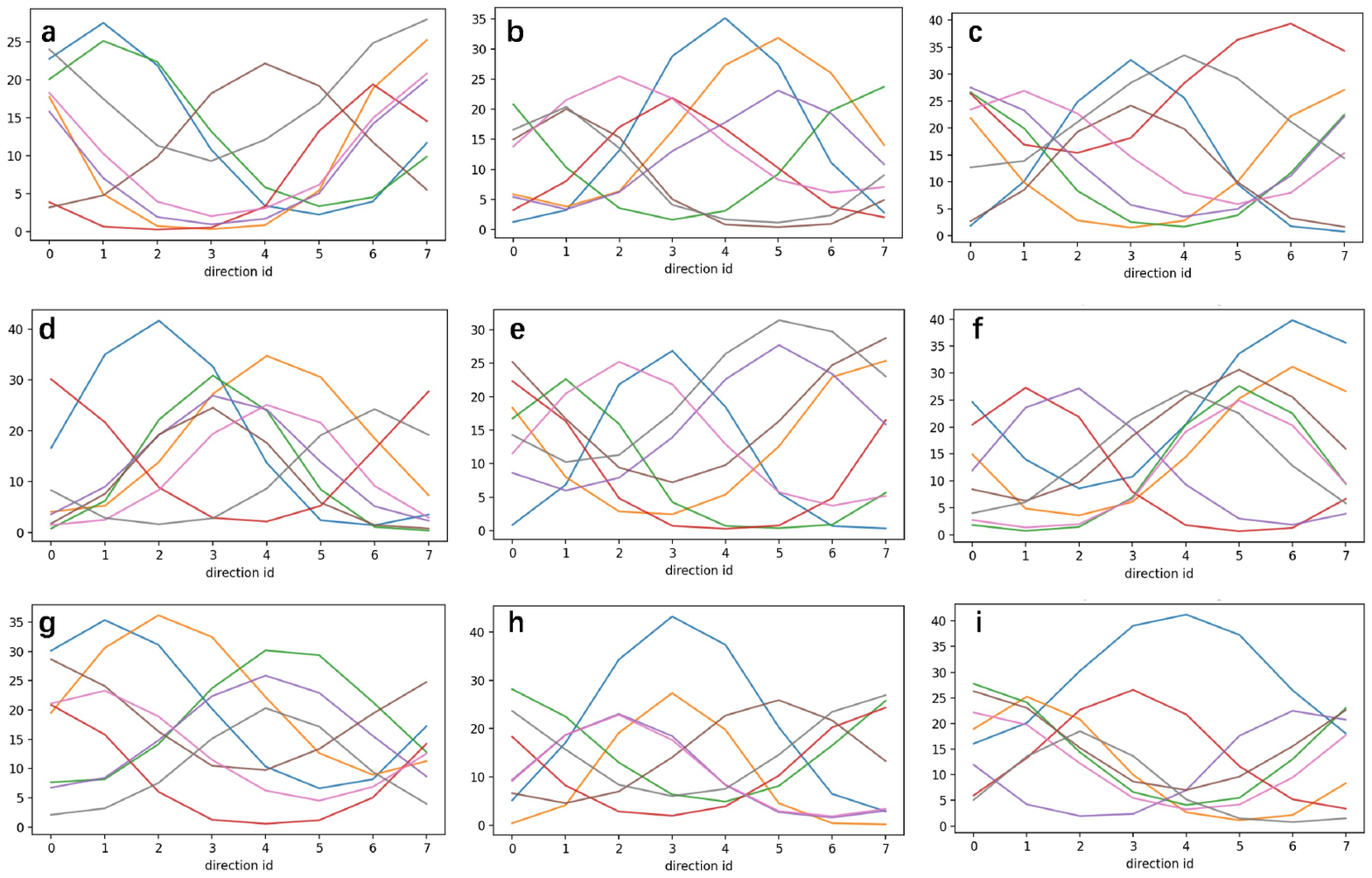}
    \caption{\textbf{Direction tuning in representative
simulated neural populations.}
\textbf{a--i}, Direction-tuning profiles across eight
reaching directions in nine representative simulated
recording examples.
Each coloured curve represents the mean firing-rate
response of an individual simulated neural unit.
Direction IDs (0--7) represent the eight reaching
conditions.
The simulated neural units exhibit heterogeneous
firing-rate magnitudes, preferred movement directions,
and direction-dependent response profiles.
Within individual neural populations, different units
exhibit distinct tuning peaks and response selectivity,
illustrating the diversity of movement-related neural
encoding generated by the simulator.}
\label{fig:qtdd_extended_tuning}
\end{figure}
\clearpage

\begin{figure}[!t]
    \centering
    \includegraphics[
    width=0.98\textwidth,
        height=0.75\textheight,keepaspectratio,
    trim=35bp 100bp 40bp 40bp,
    clip
    ]{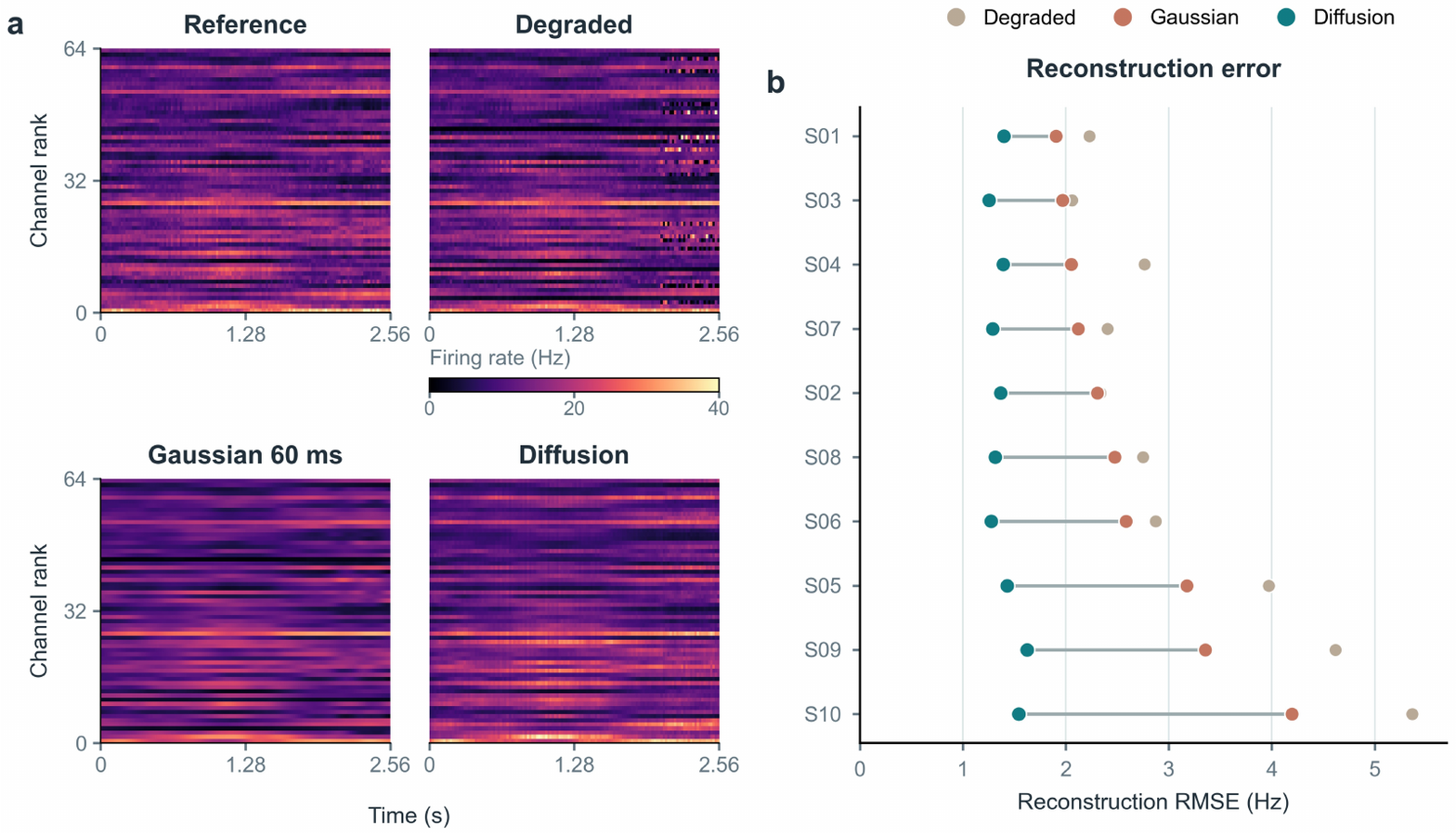}
    \caption{\textbf{Reconstruction of degraded synthetic
neural activity.}
\textbf{a}, Ground-truth firing rates, degraded firing
rates, Gaussian-smoothed firing rates with a fixed
standard deviation of 60~ms, and firing rates restored
by the trajectory-conditioned diffusion model for
the same held-out simulated window.
All four heatmaps display the same 64 neural channels
and use a common colour scale of 0--40~Hz.
Diffusion restoration reproduces major firing-rate
patterns and temporal structures disrupted by
artificial degradation.
\textbf{b}, Reconstruction RMSE relative to the synthetic
ground truth for degraded input, Gaussian smoothing,
and diffusion restoration across ten matched simulated
sessions.
Each row represents one session.
The trajectory-conditioned diffusion model achieves
lower reconstruction RMSE than Gaussian smoothing
in all ten simulated sessions, with pronounced
reductions in sessions exhibiting larger initial
reconstruction errors.
The diffusion model is conditioned on ground-truth
movement variables, whereas Gaussian smoothing
operates directly on the degraded firing rates.}
\label{fig:qtdd_extended_restoration}
\end{figure}
\clearpage

\begin{figure}[!t]
    \centering
    \includegraphics[
    width=0.98\textwidth,
        height=0.75\textheight,keepaspectratio,
    trim=10bp 140bp 10bp 40bp,
    clip
    ]{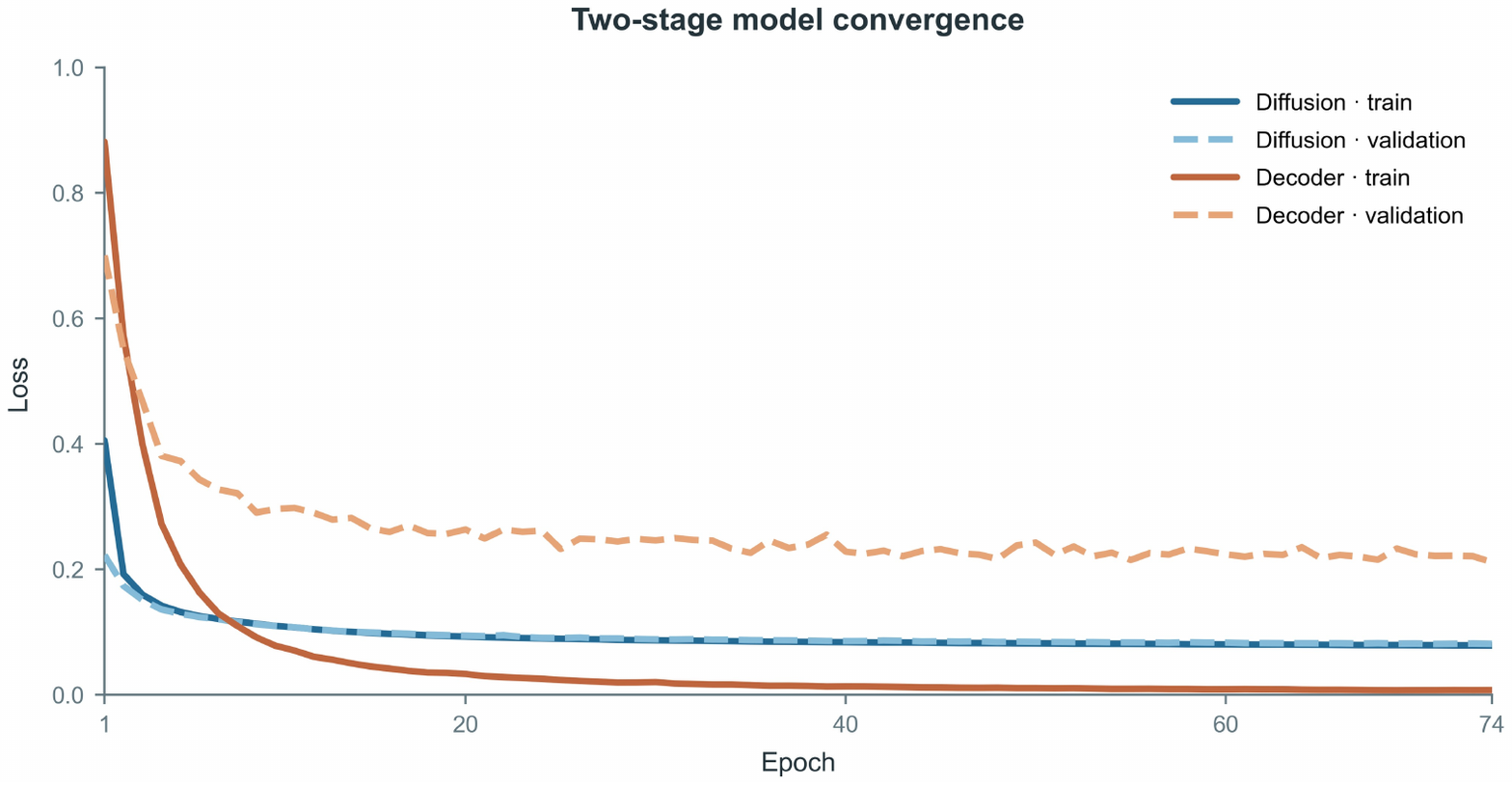}
    \caption{\textbf{Training and validation loss profiles
of the two-stage QTDD framework.}
Diffusion restoration losses from a single training
run and median position-decoding losses across
decoders are shown over 74 training epochs.
Dark and light blue curves represent diffusion
training and validation losses, respectively,
whereas dark and light orange curves represent
decoder training and validation losses.
Both stages exhibit a rapid reduction in loss
during the initial training epochs, followed
by a more gradual optimization phase.
The diffusion training and validation losses
remain closely aligned during later epochs,
while the decoder validation loss decreases
and subsequently fluctuates within a relatively
stable range.}
\label{fig:qtdd_extended_convergence}
\end{figure}
\clearpage

\begin{table}[!t]
\centering

\sffamily\fontsize{7.75bp}{10bp}\selectfont
\renewcommand{\arraystretch}{1.25}
\setlength{\tabcolsep}{6pt}

\begin{tabularx}{0.8\textwidth}{
    @{}
    >{\centering\arraybackslash}X
    >{\centering\arraybackslash}p{0.09\textwidth}
    >{\centering\arraybackslash}p{0.09\textwidth}
    >{\centering\arraybackslash}p{0.18\textwidth}
    @{}
}

\toprule
\textbf{Operation} & \textbf{Blocks} & \textbf{Kernel} & \textbf{Output shape} \\
\midrule

\multicolumn{4}{c}{
\textit{Stage I: Trajectory-conditioned diffusion teacher}} \\
\addlinespace[3pt]

Feature concatenation
& -- & -- & $128 \times 1048$ \\

Input projection (Conv1D)
& 1 & 1 & $128 \times 176$ \\

Sinusoidal embedding
& 1 & -- & $128$ \\

Condition embedding (MLP)
& 2 & -- & $176$ \\

Time- and quality-conditioned FiLM
& 7 & -- & $352$ per block \\

Dilated residual TCN
& 7 & 5 & $128 \times 176$ \\

Final TCN hidden state
& -- & -- & $128 \times 176$ \\

GroupNorm, SiLU, Conv1D, Softplus
& 1 & 1 & $128 \times 512$ \\

\midrule

\multicolumn{4}{c}{
\textit{Stage II: Diffusion-distilled trajectory decoder}} \\
\addlinespace[3pt]

Teacher projection $P_T$
& 1 & -- & $128 \times 32$ \\

Conv1D
& 1 & 1 & $128 \times 96$ \\

Residual TCN
& 4 & 5 & $128 \times 96$ \\

GroupNorm, SiLU, Conv1D
& 1 & 1 & $128 \times 32$ \\

Student projection $P_S$
& 1 & -- & $128 \times 32$ \\

Quality gating (Linear + Sigmoid)
& 1 & -- & $128 \times 32$ \\

LSTM
& 1 & -- & $128 \times 160$ \\

Quality-conditioned FiLM
& 1 & -- & $128 \times 160$ \\

Two-layer MLP
& 2 & -- & $128 \times 2$ \\

\bottomrule
\end{tabularx}

\normalfont
\caption{\textbf{Network architecture of QTDD.}
Layer configurations, numbers of blocks, convolutional
kernel sizes, and output dimensions of the two-stage
QTDD framework.
Stage I comprises a trajectory-conditioned diffusion
teacher with seven dilated residual TCN blocks.
Stage II comprises a student encoder, feature
distillation projections, quality-aware modulation,
and an LSTM-based trajectory decoder.
The output shapes are illustrated for a 128-bin
neural sequence with 512 recording channels.}
\label{tab:qtdd_architecture}

\end{table}
\clearpage

\begin{table}[!t]
\centering
\setlength{\tabcolsep}{2pt}
\renewcommand{\arraystretch}{1.12}

\sffamily\fontsize{7.75bp}{10bp}\selectfont
\begin{tabular*}{0.88\textwidth}{@{\extracolsep{\fill}}c c c c c c@{}}
\hline
\textbf{Variable} & \textbf{Dim} & \textbf{Description} &
\textbf{Variable} & \textbf{Dim} & \textbf{Description} \\
\hline

$e_t$ & 1 & Endpoint mask &
$\tilde e_t$ & 1 & Soft endpoint proximity \\

$\phi_t$ & 1 & Phase &
$\|\mathbf a_t\|_2$ & 1 & Acceleration magnitude \\

$\mathbf p_t$ & 2 & Position &
$\mathbf u_t$ & 2 & Movement heading \\

$\mathbf v_t$ & 2 & Velocity &
$\mathbf u_t^g$ & 2 & Endpoint direction \\

$\mathbf a_t$ & 2 & Acceleration &
$\mathbf d_t$ & 2 & Direction code \\

$\mathbf g_t$ & 2 & Endpoint vector &
$\Delta s_t$ & 1 & Speed change \\

$s_t$ & 1 & Speed &
$\|\mathbf p_t\|_2$ & 1 & Position norm \\

$\kappa_t$ & 1 & Curvature &
$\mathbb{I}(\Delta s_t<0)$ & 1 & Deceleration flag \\

$\delta_t$ & 1 & Endpoint distance &
$c_t^{\mathrm{traj}}$ & 24 & Trajectory condition \\

\hline
\end{tabular*}

\normalfont
\caption{\textbf{Composition of the 24-dimensional
trajectory condition.}
Definitions and feature dimensions of the movement-related
variables used to condition the diffusion restoration
process.
The trajectory condition integrates absolute position,
velocity, local movement dynamics, movement direction,
movement phase, and endpoint-related information.
Scalar and vector-valued movement variables are
concatenated into a 24-dimensional representation
temporally aligned with the neural activity.}
\label{tab:qtdd_traj_condition}

\end{table}
\clearpage

\end{document}